\documentclass[11pt,a4paper]{article}
\pdfoutput=1

\usepackage{slashed}
\usepackage{amsmath}
\usepackage{mathrsfs}
\usepackage{cite}       
\usepackage{xcolor}
\usepackage{amssymb}
\usepackage{ytableau}
\ytableausetup{centertableaux, boxsize=1.0em} 
\usepackage{amsfonts}
\usepackage{booktabs}
\usepackage{makecell}
\usepackage{multirow}
\usepackage{pdflscape}
\usepackage{bigstrut}
\usepackage{array}
\usepackage{enumitem}
\usepackage[small,bf]{caption}
\usepackage{subcaption}
\usepackage{diagbox}
\usepackage{graphicx}
\usepackage{mathbbol}
\usepackage{appendix}
\usepackage{verbatim}
\usepackage[top=2.5cm,bottom=2.5cm,left=30mm,right=30mm]{geometry}
\usepackage{listings}
\usepackage{mathtools}
\usepackage{braket}
\usepackage{floatpag}
\usepackage[colorlinks=true,urlcolor=myred,anchorcolor=black,citecolor=myred,filecolor=black,linkcolor=myred,menucolor=blue,linktocpage=true]{hyperref}
\usepackage[normalem]{ulem}
\usepackage{multicol}
\usepackage{afterpage}
\usepackage{float}
\usepackage{acro}
\usepackage{soul}
\usepackage[multiple]{footmisc}
\usepackage[capitalise]{cleveref} 
\usepackage{setspace}
\usepackage{cancel}
\usepackage{comment}
\usepackage{placeins}

\DeclareMathAlphabet{\pazocal}{OMS}{zplm}{m}{n}
\SetMathAlphabet\pazocal{bold}{OMS}{zplm}{bx}{n}
\definecolor{darkred}{RGB}{120,0,0}

\crefname{table}{Table}{Tables}

\definecolor{myred}{rgb}{0.8, 0, 0.4}
\definecolor{myblue}{cmyk}{0.8, 0.4, 0, 0.2}
\definecolor{mygreen}{rgb}{0.27, 0.64, 0.28}
\definecolor{mygray}{gray}{.95}

\newcommand{\VEV}[1]{\textcolor{red}{#1}}
\newcommand{\MATS}[1]{\left(\begin{smallmatrix} #1 \end{smallmatrix}\right)}
\newcommand{\MATP}[1]{\begin{pmatrix} #1 \end{pmatrix}}

\AddToHook{cmd/appendix/before}{\crefalias{section}{appendix}}

\makeatletter
\renewenvironment{thebibliography}[1]
{\begin{multicols}{2}[\section*{\refname}]%
		\@mkboth{\MakeUppercase\refname}{\MakeUppercase\refname}%
		\list{\@biblabel{\@arabic\c@enumiv}}%
		{\settowidth\labelwidth{\@biblabel{#1}}%
			\leftmargin\labelwidth
			\advance\leftmargin\labelsep
			\@openbib@code
			\usecounter{enumiv}%
			\let\p@enumiv\@empty
			\renewcommand\theenumiv{\@arabic\c@enumiv}}%
		\sloppy
		\clubpenalty4000
		\@clubpenalty \clubpenalty
		\widowpenalty4000%
		\sfcode`\.\@m}
	{\def\@noitemerr
		{\@latex@warning{Empty `thebibliography' environment}}%
		\endlist\end{multicols}}
\makeatother

\DeclareAcronym{BSM}{
  short = BSM ,
  long = beyond the standard model,
  pdfcomment = beyond the standard model
}
\DeclareAcronym{gCP}{
  short = gCP,
  long = generalized CP,
  pdfcomment = generalized CP
}
\DeclareAcronym{GUT}{
  short = GUT,
  long = grand unified theory,
  long-plural-form = grand unified theories,
  pdfcomment = grand unified theory
}
\DeclareAcronym{MSSM}{
  short = MSSM,
  long = Minimal Supersymmetric Standard Model,
  pdfcomment = Minimal Supersymmetric Standard Model
}
\DeclareAcronym{SM}{
  short = SM,
  long = Standard Model,
  pdfcomment = Standard Model
}
\DeclareAcronym{VEV}{
  short = VEV,
  long = vacuum expectation value,
  pdfcomment = vacuum expectation value
}

\allowdisplaybreaks
\numberwithin{equation}{section}

\begin{document}

\vspace*{2cm}
\thispagestyle{empty}
\renewcommand*{\thefootnote}{\fnsymbol{footnote}}

\begin{center}
{\bf 
{\LARGE Unveiling the \texorpdfstring{$331$}{331} structure from \texorpdfstring{$E_6$}{E6}}
}\\[8mm]
M.~Carducci$^{\,a,b~}$\footnote{E-mail: \href{mailto:marco.carducci@uniroma3.it}{\texttt{marco.carducci@uniroma3.it}}},
D.~Meloni$^{\,a,b~}$\footnote{E-mail: \href{mailto:davide.meloni@uniroma3.it}{\texttt{davide.meloni@uniroma3.it}}},
G.~Ricciardi$^{\,c,d~}$\footnote{E-mail:
\href{mailto:giulia.ricciardi@na.infn.it}
{\texttt{giulia.ricciardi2@unina.it}}},
V.~Susič$^{\,e~}$\footnote{E-mail:
\href{mailto:vasja.susic@lnf.infn.it}
{\texttt{vasja.susic@lnf.infn.it}}}\\[2mm]
$^{a}$\,{\it \small  Dipartimento di Matematica e Fisica, Università di Roma Tre,\\
Via della Vasca Navale 84, 00146, Roma, Italy} \\
$^{b}$\,{\it \small INFN Sezione di Roma Tre, Via della Vasca Navale 84, 00146, Roma, Italy} \\
$^{c}$\,{\it \small  Dipartimento di Fisica ``Ettore Pancini'', Università degli Studi di Napoli ``Federico II'',\\
Via Cintia 21, Napoli, Italy} \\
$^{d}$\,{\it \small INFN Sezione di Napoli, Complesso Univ. Monte S. Angelo, I-80126 Napoli, Italy} \\
$^{e}$\,{\it \small No current institutional affiliation}
\end{center}

\vskip 5mm      
\begin{abstract}
\noindent 
We present an $E_6$-based realization of the
$G_{331}\equiv SU(3)_C\times SU(3)_L\times U(1)_X$ gauge
scenario, which emerges through the vacuum dynamics of scalar
fields transforming in the $650$ and $78$ representations of
$E_6$. We construct a vacuum of the associated scalar potential realizing the symmetry-breaking pattern
$E_6\rightarrow G_{331}\rtimes\mathbb{Z}_2^{CL}$.
A central result of our analysis is that $650+78$ is the minimal scalar sector realizing this pattern: multiple adjoint representations alone cannot produce a $331$ vacuum preserving the discrete color-left ($CL$) parity. We further investigate the resulting scalar spectrum and present a benchmark point at which the constructed vacuum is a tree-level local minimum, providing a framework for the construction of an $E_6$-based $331$ model.
\end{abstract}

\renewcommand*{\thefootnote}{\arabic{footnote}}
\setcounter{footnote}{0}
%
\clearpage
\vfill
\tableofcontents
\section{Introduction}
\label{sec:intro}
The Standard Model provides a remarkably successful description of particle physics, yet several open questions might suggest that it could be embedded into a larger theoretical framework~\cite{SLANSKY19811,Georgi:1999wka}. Among the possible extensions, gauge theories based on exceptional groups are particularly appealing, both because of their rich representation structure and because they naturally arise in the String Theory scenario~\cite{Witten:1985xb,Candelas:1985en,Greene:1986qva}. The $E_6$ gauge group provides a natural framework for embedding the usual Grand Unified Theories~\cite{Gursey:1975ki}, such as $SU(5)$ and $SO(10)$. Several tools, including tensor methods and Clebsch-Gordan coefficients, have been developed for the study of $E_6$ representations~\cite{Kephart:1981gf,Anderson:1999em,Anderson:2000ni,Anderson:2001sd,Anderson:2000ys,Koh}.
From a phenomenological perspective, also in supersymmetric scenarios, $E_6$-based models have been extensively studied as possible extensions of the Standard Model~\cite{Ruegg:1979fr,Barbieri:1980vc,Gursey:1980uj,Gursey:1978fu,Achiman:1978vg,BUCCELLA1987115,Kugo:1994qr,Bando:1999km,Ma:1995xk,DiLuzio:2011mda,Babu:2015psa,Caravaglios:2006aq,Caravaglios:2005gf,Morisi:2005lvk,Chakrabortty:2008zk,Cai:2016ymq,Schwichtenberg:2017xhv}.

A modern approach to the symmetry-breaking chain has been developed in~\cite{Babu:2023zsm,Babu:2024ecl,Susic:2014wpe}. In particular, in~\cite{Babu:2023zsm}, the authors investigate the scalar potential of the $650$ representation of $E_6$ and identify vacuum configurations leading to several possible intermediate symmetries, including the trinification group $SU(3)_C\times SU(3)_L\times SU(3)_R\equiv G_{333}$, sometimes abbreviated to just $333$.\footnote{
    For applications of the trinification group, see e.g.~\cite{Babu:2021hef,Babu:1985gi,Pelaggi:2015kna}.
} 
This analysis is further developed in~\cite{Babu:2024ecl}, where a realistic non-supersymmetric $E_6$ GUT is constructed, with the $650$ responsible for the first stage of symmetry breaking and the $351'$ and $27$ representations employed for the subsequent breaking to the Standard Model and for the realization of a realistic Yukawa sector.\footnote{
    Note that the simultaneous presence of $351$ and $351'$ would violate asymptotic freedom constraints~\cite{Kephart:1981gf}.
}

Building on these results, in this work we investigate a different symmetry-breaking pattern in which the $SU(3)_C\times SU(3)_L\times U(1)_X\equiv G_{331}$ gauge symmetry emerges directly from $E_6$.\footnote{
    Some early considerations regarding this embedding can be found in e.g.~\cite{Sanchez:2001ua,Popov:2022yeh}.
} 
We shall sometimes refer to it in abbreviated form simply as $331$.
Rather than focusing on the breaking into the trinification group, we explore whether the $G_{331}$ structure can be obtained through a suitable combination of vacuum expectation values (VEVs) in the $650$ and $78$ representations. In particular, we analyze the Standard Model singlet directions contained in these representations and study the corresponding scalar potential and mass spectrum for the breaking $E_6\rightarrow G_{331}\rtimes\mathbb{Z}_2^{CL}$, where $\mathbb{Z}_2^{CL}$ is a discrete color-left ($CL$) parity. 

The paper is organized as follows. In~\cref{sec:E6realm} we review the general structure of the exceptional group $E_6$ and recapitulate the trinification vacuum results obtained in~\cite{Babu:2023zsm,Babu:2024ecl}. In~\cref{sec:E6based331} we consider the extended model with the scalar sector $650+78$ and analyze both a $333$ and a $331$ scenario with preserved $CL$ parity. We then conclude in \cref{sec:summary}.
Finally, some side comments and technical remarks have been relegated to Appendices~\ref{app:basic331}--\ref{app:proxies}, while Appendix~\ref{app:331-results} contains the explicit expressions for the $331$ result.

\section{The \texorpdfstring{$E_6$}{E6} realm}
\label{sec:E6realm}

According to Cartan's classification, finite-dimensional complex simple Lie algebras belong to four infinite series: $A_\ell$, $B_\ell$, $C_\ell$ and $D_\ell$, together with five exceptional types: $G_2$, $F_4$, $E_6$, $E_7$ and $E_8$~\cite{Hesselbach:1999ydn,SLANSKY19811,Georgi:1999wka,vanderWaerden1933}. The compact real forms of the classical series correspond, up to global form, to the compact Lie groups $SU(\ell+1)$, $SO(2\ell+1)$, $USp(2\ell)$ and $SO(2\ell)$, respectively. Similarly, each exceptional complex simple Lie algebra admits a compact real form, corresponding to the exceptional compact Lie groups.\footnote{
    Recent studies of the role of the special embedding $G_2\subset E_6$ in dark matter have been presented in~\cite{Masi:2026fns,Masi:2026yqd}, while other applications of $E_6$ to dark matter have been explored, see e.g.~\cite{Belyakova:2026xvd,Schwichtenberg:2017xhv}.
}

The exceptional group $E_6$ admits several complementary descriptions, ranging from algebraic, octonionic, magic-square, and triality-based constructions~\cite{Britto:2017pjo,GRECH1991309,Grech1985AboutGR,wangberg2007structuree6,Cacciatori:2009qu,Gunaydin:2025uha,Singh:2025xxv,Manogue_2010,dray2010octonioniccayleyspinorse6,Stepanov,Ramond:1976aw} to formulations in terms of roots and highest weights~\cite{Georgi:1999wka}. Some of the octonionic constructions discussed in the literature concern non-compact real forms of $E_6$; throughout this work, we refer to the compact real form relevant for GUT gauge theories. Within the root-and-weight approach, Dynkin diagrams provide a systematic construction of the fundamental $27$ representation, as discussed e.g.~in~\cite{Touwen:2018}. The octonionic and Jordan-algebraic approach, in turn, underlies the first phenomenological analysis of $E_6$ presented in~\cite{Gursey:1975ki}.
Exceptional groups naturally arise in string theory, most notably in compactifications of the $E_8\times E_8$ heterotic string. In particular, within the standard embedding on a suitable Calabi--Yau threefold with $SU(3)$ holonomy, the spin connection of the internal manifold is identified with an $SU(3)$ gauge connection embedded into one of the two $E_8$ factors. The unbroken four-dimensional gauge group descending from this $E_8$ factor is then given by the commutant of $SU(3)$ in $E_8$, namely $E_6$~\cite{Candelas:1985en,Greene:1986qva,Witten:1985xb}. The internal $SU(3)$ is the structure group associated with the compactification and does not represent an additional unbroken four-dimensional gauge factor.
Under the maximal subgroup $E_6\times SU(3)$, the adjoint representation $248$ of $E_8$ decomposes as
\begin{equation}
    248=(78,1)
    \oplus(27,3)
    \oplus(\overline{27},\overline{3})
    \oplus(1,8)\,.
\end{equation}
This is a group-theoretic branching rule, which organizes the fields before the compactification zero modes are selected. In particular, the branching alone does not determine the four-dimensional massless spectrum: the latter depends on the zero modes of the internal differential operators, whose multiplicities are determined by the dimensions of the appropriate bundle-valued cohomology groups on the Calabi--Yau manifold. In this setting, the Yukawa couplings among the surviving four-dimensional fields arise from the reduction of the ten-dimensional interactions and are determined by overlap integrals of the corresponding internal zero-mode wavefunctions. Their values therefore depend on the geometry and complex structure of the chosen compactified manifold, as well as on the associated bundle data. For a Calabi--Yau threefold with $SU(3)$ holonomy, the standard embedding preserves $\mathcal{N}=1$ supersymmetry in four dimensions, so that the massless fields are organized into $\mathcal{N}=1$ supermultiplets. For a detailed discussion of the underlying theory and its phenomenological implications, see e.g.~\cite{Greene:1986qva}, while related constructions in $F$-theory and other superstring scenarios can be found in e.g.~\cite{Callaghan:2013yqv,DONG1988515,Breit:1985ud,Cecotti:1985by}.

In what follows, we briefly review some of the elements of $E_6$ theory relevant for our subsequent investigation.

\subsection{Unraveling the \texorpdfstring{$E_6$}{E6} structure}
\label{sec:E6structure}
In this section, we briefly recall the $E_6$ structure relevant for our construction, largely following~\cite{Babu:2023zsm,Babu:2024ecl}. For a detailed introduction to the group and its representations, we refer to~\cite{Susic:2014wpe} and references therein.\\
The $\mathfrak{e}_6$ Lie algebra has dimension $78$, corresponding to the $78$ generators of the group $E_6$. A convenient way to organize these generators is through suitable subalgebras, which is naturally achieved through branching rules, describing how a representation of a Lie algebra decomposes into irreducible representations of a chosen subalgebra. These decompositions can be systematically obtained using the affine Dynkin diagram method~\cite{SLANSKY19811,Georgi:1999wka}. A particularly useful example is provided by the trinification subalgebra,
$\mathfrak{su}(3)_C\times\mathfrak{su}(3)_L\times\mathfrak{su}(3)_R$, under which the adjoint representation of $E_6$ decomposes as
\begin{equation}
78=(8,1,1)\oplus(1,8,1)\oplus(1,1,8)\oplus (3,\overline{3},\overline{3})\oplus (\overline{3},3,3).
\label{eq:78-decompose-333}
\end{equation}
 This choice of embedding follows the convention adopted by Slansky~\cite{SLANSKY19811}, although other embeddings can be considered. Following the notation of~\cite{Susic:2014wpe}, we label the generators of the $\mathfrak{su}(3)^3$ by $t^A_C \, , \, t^A_L\,,\, t^A_R$, where the index $A=1,...,8$ denotes the adjoint index. The remaining $27 + 27$ generators are denoted by $t^{\alpha}_{\;\; aa'}$ and $\overline{t}_{\alpha}^{\;\; a a'}$, where Greek letters $\alpha\beta\gamma\ldots$ are used for indices of $\mathfrak{su}(3)_C$, the Latin $abc\ldots$ for $\mathfrak{su}(3)_L$, and the primed $a'b'c'\ldots $ for $\mathfrak{su}(3)_R$.
The generators $t$ and $\overline{t}$ form a complex basis, analogous to the raising and lowering operators of $\mathfrak{su}(2)$. Consequently, the structure constants are not necessarily real in this basis. A real basis can instead be constructed from the combinations $\tfrac{1}{2}\bigl(t^{\alpha}_{\;\; aa'}+\overline{t}_{\alpha}^{\;\; a a'}\bigr)$ and $\tfrac{1}{2i}\bigl(t^{\alpha}_{\;\; aa'}-\overline{t}_{\alpha}^{\;\; a a'}\bigr)$, in direct analogy with the $\mathfrak{su}(2)$ case.

Under the trinification subalgebra, the fundamental representation can be decomposed as
\begin{align}
    27&=
        (3,3,1)\oplus(1,\overline{3},3)\oplus(\overline{3},1,\overline{3})
        \equiv L^{\alpha a}\oplus M_a{}^{a'}
        \oplus N_{a'\alpha}.
        \label{eq:27-breakdown-333}
\end{align}
The tensor components $27^{i}$ can thus equivalently be arranged into three $3\times3$ matrices, denoted by $L^{\alpha a}$, $M_{a}{}^{a'}$, and $N_{a' \alpha}$, respectively, following the notation of~\cite{Kephart:1981gf}. The index structure of these matrices encodes their transformation properties, while the explicit action of the generators on them is given in~\cite{Susic:2014wpe}. More generally, higher-dimensional representations can be constructed from tensor products of lower-dimensional ones using the tensor method, whose introduction can be found in~\cite{Georgi:1999wka}.

Taking the decomposition of Eq.~\eqref{eq:27-breakdown-333} one step further, the $27$ breaks down into SM irreps as
\begin{equation}
    27=(Q\oplus L\oplus d^c\oplus u^c\oplus e^c)\oplus (d'\oplus d'^c\oplus L'\oplus L'^c)\oplus (\nu^c\oplus n),
\end{equation}
where the corresponding SM irreps transform as
\begin{align}
        Q &\sim (3,2,+\tfrac{1}{6}), &
        d^c,d'^c&\sim (\overline{3},1,+\tfrac{1}{3}), &
        L,L' &\sim (1,2,-\tfrac{1}{2}), &
        e^c &\sim (1,1,+1),
            \notag\\
        u^c &\sim (\overline{3},1,-\tfrac{2}{3}), &
        d'&\sim (3,1,-\tfrac{1}{3}), &
        L'^c&\sim (1,2,+\tfrac{1}{2}),&
        \nu^c,n &\sim (1,1,0),
            \label{eq:27-breakdown-SM}
\end{align}
and under $SU(2)_L$ we decompose the non-trivial pieces as
\begin{align}
    Q&=(u,d),& 
    L&=(\nu,e),&
    L'&=(\nu',e'),&
    L'^c&=(\nu'^c,e'^c).
    \label{eq:27-breakdown-SM2}
\end{align}
The irrep labels are based on fermion irreps in the SM. This decomposition facilitates the specification of SM-singlets in any $E_6$ representation, which we shall make use of later.

\subsection{Invariants and contractions}
\label{sec:E6inv}

Within the $E_6$ framework, we introduce several additional tensors alongside the familiar Kronecker and Levi-Civita tensors for use throughout our calculations.\footnote{
    The transformation properties of these tensors can be found in Ref.~\cite{Kephart:1981gf}.
}
The symmetric tensor product of three fundamental $27$s contains an $E_6$-invariant tensor $d_{ijk}$, and analogously for $d^{ijk}$, where indices $i,j,k$ go from $1$ to $27$. On the other hand, the antisymmetric tensor $f_{abc}$, with $a,b,c$ adjoint indices that take values from $1$ to $78$, corresponds to the $E_6$ structure constants and can thus be built from the adjoint $78$.

From the components $\psi^i$ of a $27$-plet one can construct the quadratic invariant employing the matrices in~\cref{eq:27-breakdown-333}:
\begin{equation}
    I_2\equiv \psi^*_i \psi^i=\mathrm{Tr}(\mathbf{L^\dagger L}+\mathbf{M^\dagger M}+\mathbf{N^\dagger N})\,.
\end{equation}
The cubic invariant is given by
\begin{align}
        I_3&\equiv \tfrac{1}{3!}\,d_{ijk} \psi^i \psi^j \psi^k=
         -\mathrm{det}(\mathbf{L})+\mathrm{det} (\mathbf{M})-\mathrm{det}(\mathbf{N})-\mathrm{Tr}(\mathbf{LMN}),
\end{align}
and similarly for $\overline{I}_3$. The normalization is such that $d_{ikl}d^{jkl}=10\delta_{i}{}^{j}$. From the $d$-tensor one can also construct a four-tensor
\begin{equation}
    D^{ij}{}_{kl}=d_{klm}\,d^{ijm}\,.
\end{equation}
The relations between these invariant tensors and contractions of the various irreducible representations can be found in~\cite{Kephart:1981gf,Ruegg:1979fr}.

\subsection{Trinification vacua}
\label{sec:E6vacua}
In this section we review the $E_6$ symmetry-breaking framework developed in~\cite{Babu:2023zsm,Babu:2024ecl}, focusing on the breaking to the trinification group via the representation $650$. These results will be useful for the discussion that follows.

Following~\cite{Babu:2023zsm}, the most general renormalizable potential involving $\mathbf{X}\equiv 650$ can be written as\footnote{
    As noted in~\cite{Babu:2023zsm}, the group-theoretic multiplicity of invariants, involving several $E_6$ representations, can be computed using the \texttt{LiE} software package~\cite{vanLeeuwen1992}, which helps in the systematic construction of the effective operator basis.
}
\begin{align}
\label{eq:potential-650}
        V_{650}(\mathbf{X})&= 
            M^2_X\, \mathrm{Tr}(\mathbf{X}^2)+m_1\, \mathrm{Tr}(\mathbf{X}^3)+ m_2\, X^i_{\; l} X^j_{\; m}X^k_{\; n} d^{lmn} d_{ijk}
            \notag \\
            &\quad +\lambda_1(\mathrm{Tr}(\mathbf{X}^2))^2+\lambda_2 \,\mathrm{Tr}(\mathbf{X}^4)+ \lambda_3(\mathbf{X}^2)^k_{\; i}(\mathbf{X}^2)^l_{\; j}D^{ij}_{\;\;kl}
            \notag \\
            &\quad + \lambda_4 \, X^i_{\; i'}X^j_{\; j'}X^k_{\; k'}X^l_{\; l'}D^{i'j'}_{\; \; \; \; kl}D^{k'l'}_{\; \; \; \; ij}+\lambda_5 \, X^i_{\; l}X^j_{\; m}(\mathbf{X}^2)^k_{\; n}d^{lmn}d_{ijk}\,,
\end{align}
where the boldfaced $\mathbf{X}$ indicates its matrix form and $X^i{}_{j}$ the components of such a matrix. It must satisfy the conditions
\begin{align}
    \mathbf{X}^\dagger &= \mathbf{X}, &
    \mathrm{Tr}(\mathbf{X})&=0, &
    \mathrm{Tr}(\mathbf{X}\,t_A)&=0
\end{align}
for all $E_{6}$ generators $t_A$ ($A$ can take values from $1$ to $78$). All parameters $M^2_{X},m_{1,2},\lambda_{1,2,3,4,5}$ are real and all the indices $ijk\ldots$ in invariants run from $1$ to $27$. 

For any SM-preserving vacuum, the relevant directions of the $650$ are the 
$11$ SM-singlets, denoted by $(s,a,z,x_1,x_2,X_3,y_1,y_2,Y_3)$. Here, lowercase letters denote real states, while uppercase letters denote complex states and therefore account for two degrees of freedom. Their explicit expressions, in the basis adapted to $LR$ parity, can be found in~\cite{Babu:2023zsm}, while their $G_{333}$ decomposition is given in~\cref{tab:650SMSinglets}.
The real scalar fields are normalized with a factor of $1/2$, and complex ones with $1$ (canonical normalization when kinetic terms are defined as in \cref{sec:E6based331massbosons}). Accordingly, we have:
\begin{equation}
    X^i{}_{j}X^*{}_{i}{}^{j}=\tfrac{1}{2}(s^2+a^2+x_1^2+x_2^2+y_1^2+y_2^2+z^2)+|X_3|^2+|Y_3|^2,
\end{equation}
where $X_3,Y_3$ are the only SM-singlet states with off-diagonal entries in the tensor representation $\mathbf{X}$ of the 650.

\begin{table}[H]
    \centering
    \begin{tabular}{ccc}
        \toprule
        $G_{333}$ irrep & LR parity & SM-singlets inside \\
        \midrule
        $(\mathbf{1}, \mathbf{1}, \mathbf{1})$ & $+1$ & $s$ \\[6pt]
        $(\mathbf{1}, \mathbf{1}, \mathbf{1})$ & $-1$ & $a$ \\[6pt]
        $(\mathbf{1}, \mathbf{1}, \mathbf{8})$ & & $x_1, \, x_2, \, \mathrm{Re}(X_3), \, \mathrm{Im}(X_3)$ \\[6pt]
        $(\mathbf{1}, \mathbf{8}, \mathbf{1})$ & & $z$ \\[6pt]
        $(\mathbf{1}, \mathbf{8}, \mathbf{8})$ & & $y_1, \, y_2, \, \mathrm{Re}(Y_3), \, \mathrm{Im}(Y_3)$ \\
        \bottomrule
    \end{tabular}
    \caption{Location of $11$ SM-singlets from the $650$ of $E_6$ in terms of trinification irreps.}
    \label{tab:650SMSinglets}
\end{table}

For breaking to the trinification group $G_{333}$, only the singlet states  $s$ and $a$ are relevant. Restricted to these directions, the scalar potential takes the form
\begin{equation}
    V(s,a)=\frac{1}{2}M_{X}^2(s^2+a^2)-\frac{1}{3}ms(s^2-3a^2)+\frac{1}{4}\lambda(s^2+a^2)^2,
    \label{eq:650-potential-sa1}
\end{equation}
where $m$ and $\lambda$ are combinations of original parameters in Eq.~\eqref{eq:potential-650}:
\begin{align}
    m &:=\sum^2_{k=1}\alpha_km_k, &
    \lambda &:=\sum^5_{l=1}\beta_l \lambda_l,
\end{align}
with coefficients which take the values:
\begin{align}
    \alpha_k &=\tfrac{1}{4\sqrt{3}}(1,10),&
    \beta_l&=\tfrac{1}{18}(18,1,7,34,4).
    \label{eq:650-potential-sa3}
\end{align}

This restricted potential develops three minima in a suitable parameter region (\hbox{$M^{2}_X<0$,} \hbox{$\lambda >0$,} \hbox{$m\neq 0$}) and exhibits a two-dimensional realization of dihedral symmetry $D_{3}$, as shown in \cite{Babu:2023zsm}. The discrete $D_{3}$ symmetry originates from permuting the three group factors of $SU(3)^3$, hence it can also be understood as the permutation group $S_3$. It is generated by three parities, denoted by $LR\,,\,CL\,,\,CR$, which exchange pairs of group factors and generate the corresponding $\mathbb{Z}_2$ subgroups, denoted by $\mathbb{Z}_2^{LR}\equiv LR\,,\, \mathbb{Z}_2^{CL}\equiv CL\,,\,\mathbb{Z}_2^{CR}\equiv CR$, respectively. Furthermore, a trinification vacuum configuration for the $650$ was shown to select one of the three possible parities, leaving the corresponding $\mathbb{Z}_2$ subgroup unbroken. By constructing the $\mathfrak{e}_6$ algebra elements
\begin{align}
        A_{LR} & 
            :=\tfrac{1}{2i}\bigl(t^1_{\;22}-\overline{t}_1^{\;22} \bigr)+\tfrac{1}{2i}\bigl(t^1_{\;11}-\overline{t}_1^{\;11} \bigr), &
        B_{LR}  &
            :=\tfrac{1}{2i}\bigl(t^1_{\;33}-\overline{t}_1^{\;33} \bigr)-t^7_C,
            \notag\\[3pt]
        A_{CL} & 
            :=\tfrac{1}{2i}\bigl(t^2_{\;21}-\overline{t}_2^{\;21} \bigr)+\tfrac{1}{2i}\bigl(t^1_{\;11}-\overline{t}_1^{\;11} \bigr), &
        B_{CL} & 
            :=\tfrac{1}{2i}\bigl(t^3_{\;31}-\overline{t}_3^{\;31} \bigr)-t^7_R,
            \notag\\[3pt]
        A_{CR} & 
            :=\tfrac{1}{2i}\bigl(t^2_{\;12}-\overline{t}_2^{\;12} \bigr)+\tfrac{1}{2i}\bigl(t^1_{\;11}-\overline{t}_1^{\;11} \bigr), &
        B_{CR}  &
            :=\tfrac{1}{2i}\bigl(t^3_{\; 13}-\overline{t}_3^{\;13} \bigr)-t^7_L,
\end{align}
one can define the parities as
\begin{align}
    P_{LR}&
        := e^{i\pi A_{LR}}\, e^{i\pi B_{LR}}, &
    P_{CL}&
        := e^{i\pi A_{CL}}\, e^{i\pi B_{CL}}, &
    P_{CR}&
        := e^{i\pi A_{CR}}\, e^{i\pi B_{CR}},
\end{align}
where $P^2_{IJ}=1$. The action of these parities on the $27$ is found to be:
\begin{equation}
    \begin{split}
        P_{LR} &: (\mathbf{L}\,,\,\mathbf{M}\,,\,\mathbf{N})\rightarrow (\mathbf{N}^T\,,\,\mathbf{M}^T\,,\,\mathbf{L}^T)\,,\\
        P_{CL} &: (\mathbf{L}\,,\,\mathbf{M}\,,\,\mathbf{N})\rightarrow (\mathbf{L}^T\,,\,-\mathbf{N}^T\,,\,-\mathbf{M}^T)\,,\\
        P_{CR} &: (\mathbf{L}\,,\,\mathbf{M}\,,\,\mathbf{N})\rightarrow (-\mathbf{M}^T\,,\,-\mathbf{L}^T\,,\,\mathbf{N}^T)\,.
    \end{split}
\end{equation}
The group elements of $D_3$ can then be written as
\begin{equation}
    D_3=\{\mathbf{1}\,,\,P_{CLR}\,,\,P^2_{CLR}\,,\,P_{LR}\,,\, P_{CL}\,,\, P_{CR} \}\,,
\end{equation}
where the element $P_{CLR}\equiv P_{LR}P_{CR}$ generates a $\mathbb{Z}_3$ cyclic subgroup.\footnote{
    The action of the parities can be extended to any other representation of $E_6$ using tensor products, as shown in~\cite{Babu:2023zsm}.
} 

In~\cite{Babu:2023zsm}, the authors focused on the case where the remnant $\mathbb{Z}_2$ is the $LR$-symmetric vacuum. In this case the full preserved symmetry is $G_{333}\rtimes \mathbb{Z}_2^{LR}$, where the semi-direct product is necessary since elements of $D_3$ do not commute with those of $G_{333}$, i.e. they act on $G_{333}$ elements non-trivially. In this work, the $CL$-symmetric vacuum will be of main interest, since $CL$ parity is a possible discrete symmetry of the group $G_{331}$ that we are interested in.

We conclude this section by discussing the broader context of the trinification solution:
\begin{itemize}[itemsep=0.0cm]
    \item 
        Since the representation $650$ is the only nontrivial $E_{6}$ irrep below dimension $1000$ to contain a trinification singlet, it is essentially the only viable choice for a trinification vacuum to emerge.
    \item
        Whenever symmetry breaking is demanded from a single irreducible representation, there may be limitations 
        to subgroups it can break into, even if it has the required singlet directions. One such consideration is Michel's conjecture~\cite{Michel:1980SSB}, which can be stated as follows:
        \begin{quote}
            \emph{
            Given a $G$-invariant renormalizable potential and a Higgs field in a single irreducible representation $R$ of $G$, the subgroup $H$ that remains unbroken in the vacuum, i.e.~minimum, is ``maximally isotropic'': among the possible stabilizers of the irrep $R$ it must be maximal.
            }
        \end{quote}
        For our case, we know trinification $G_{333}\rtimes D_{3}$ is a maximal subgroup of $E_{6}$. Since the $G_{333}$-singlets in the irrep $650$ can only preserve one of the parities, the subgroup $G_{333}\rtimes \mathbb{Z}_{2}^{CL}$ must be maximal among the isotropy subgroups of the representation $650$, and the existence of this vacuum is in accordance with Michel's conjecture. The conjecture would also imply that any subgroup of this solution, such as $G_{331}\rtimes \mathbb{Z}_{2}^{CL}$ or $G_{331}$, could not emerge as the unbroken symmetry of a vacuum from a single $650$.
        \par
        We advocate, however, some caution in using Michel's conjecture. 
        Although it has been explicitly verified e.g.~for the adjoint representation of $SU(N)$~\cite{Ruegg:1980gf}, its validity does not extend to arbitrary representations. Known counterexamples include the $75$ of $SU(5)$~\cite{Abud:1984ni}. Curiously, $SU(5)\subset E_{6}$ and for their representations $75\subset 650$. Ultimately, reliance on the conjecture cannot replace an explicit analysis of the $V_{650}$ potential.
\end{itemize}

\section{Exploring the \texorpdfstring{$331$}{331} scenario}
\label{sec:E6based331}

In this section we investigate the conditions under which a $G_{331}$ scenario can emerge from $E_{6}$ symmetry. We reexamine the representation $650$ in \cref{sec:E6based331warmup}, and study the adjoint $78$ in \cref{sec:E6based331adj}, 
showing that neither representation alone can give a $331$ vacuum. We then consider the combined $650+78$ case in \cref{sec:E6based331combined}, finding a viable $331$ solution with $CL$ parity in \cref{sec:E6based331combinedvacuum}.  

\subsection{Preliminaries}
\label{sec:E6based331cons}

Before analyzing any potentials, we take a closer look at the embedding $G_{331}\hookrightarrow E_{6}$.

In the $E_6$ framework~\cite{Babu:2024ecl}, the hypercharge is embedded as
\begin{align}
    Y_{E_6} &=\tfrac{1}{\sqrt{3}}\,t^8_L+\tfrac{1}{\sqrt{3}}\,t^8_R+t^3_R.
\end{align}
Comparing this expression with the $G_{331}$ definition for hypercharge
\begin{equation}
    Y_{G_{331}}=\beta \, t^8_L+X\, \mathbf{1},
\end{equation}
one may directly identify $\beta=\frac{1}{\sqrt{3}}$ and $X=\frac{1}{\sqrt{3}}t^8_R+t^3_R$. The latter identification determines the $U(1)_{X}$ factor in $G_{331}$. A brief review of the $G_{331}$ gauge theory is provided in~\cref{app:basic331}.

Consider now the third trinification factor $SU(3)_R$ that breaks into the $X$-charge under $G_{333}\to G_{331}$. As noted in~\cite{Babu:2024ecl}, one can define two salient $SU(2)$ subgroups of $SU(3)_R$ by specifying the generators:
\begin{align}
    SU(2)_{R}&:=\left\{t^1_R,t^2_R,t^3_R \right\},\\
    SU(2)_{R'}&:=\left\{t^6_R,t^7_R,t_{R'} \right\},
\end{align}
where, using the standard normalization $t^a=\lambda^a/2$, with $\lambda^a$ the Gell-Mann matrices,
the $R'$ generator and its charge are defined as
\begin{align}
    t_{R'}&:=-\frac{1}{2}t_R^3
    +\frac{\sqrt{3}}{2}t_R^8.
    \label{eq:definition-Rp-charge}
\end{align}
The $SU(2)_{R}$ subgroup rotates between the 1st and 2nd component of an $SU(3)_R$ triplet, while $SU(2)_{R'}$ rotates between the 2nd and 3rd components. Concerning the fundamental representation $27$, $SU(2)_{R}$ performs the 1-2 rotation of columns in $M$ and rows in $N$, while $SU(2)_{R'}$ performs analogous 2-3 rotations. The two subgroups will later help with classifying $G_{331}$ irreps. 
Crucially, note that $SU(2)_{R'}$ commutes with $G_{331}$ and that the generators $t_{R'}$ and $X$ are orthogonal with respect to the Killing form.

Finally, it is convenient for classifying $331$ states to also introduce the following Weyl operator (see~\cref{app:Weylgroup} for a brief review of the Weyl group):
\begin{equation}
    W_2^R:=e^{i\pi t_R^6}.
\end{equation}
Let us mention that $W_2^R$ is a representative of the corresponding Weyl transformation and does not necessarily define an order-two operator on arbitrary $E_6$ representations. Indeed, its square can act non-trivially on doublet states. However, when restricted to the integer-spin singlet sector considered here, $(W_2^R)^2$ acts trivially, allowing us to regard $W_2^R$ as a $\mathbb{Z}_2$ parity within this sector.

\subsection{Warm-up: the $650$ potential}
\label{sec:E6based331warmup}

As a first step towards the $G_{331}$ scenario, let us consider again the scalar potential of Eq.~\eqref{eq:potential-650} that contains only the irrep $650$.

The first step is to identify which combinations of $11$ SM-singlets in~\cref{tab:650SMSinglets} are singlets under $G_{331}$. While the original singlets are written in the $LR$ basis, the $CL$ basis is the more convenient choice when working with the group $G_{331}$. As prescribed in~\cite{Babu:2023zsm,Babu:2024ecl}, one can rotate between the two bases by means of the parity operators $P$. 
The singlets in the $CL$ basis can be written as follows:\footnote{
    Translation from \cite{Babu:2023zsm} to this paper: $s'\mapsto s$, $a'\mapsto a$, $X_{3}\mapsto X_{3}^*$, $Y_{3}\mapsto Y_{3}^{*}$.
}
\begingroup
\allowdisplaybreaks
{\footnotesize
\begin{align}
s &\simeq -\tfrac{1}{3\sqrt{3}}\left(uu^*+dd^*+d'd'^*\right)
+\tfrac{1}{6\sqrt{3}}\left(u^cu^{c*}+d^cd^{c*}+d'^cd'^{c*}\right)\nonumber\\
&\quad+\tfrac{1}{6\sqrt{3}}\Big(ee^*+e'e'^*+e^ce^{c*}+e'^ce'^{c*}+\nu\nu^*+\nu'\nu'^*+\nu'^c\nu'^{c*}+\nu^c\nu^{c*}+nn^*\Big)\nonumber \,,\\[3mm]
a &\simeq -\tfrac{1}{6}\left(u^cu^{c*}+d^cd^{c*}+d'^cd'^{c*}\right)
+\tfrac{1}{6}\Big(ee^*+e'e'^*+e^ce^{c*}+e'^ce'^{c*}+\nu\nu^*+\nu'\nu'^*+\nu'^c\nu'^{c*}+\nu^c\nu^{c*}+nn^*\Big)\nonumber\,,\\[3mm]
x_1 &\simeq \tfrac{1}{3\sqrt{2}}u^cu^{c*}
-\tfrac{1}{6\sqrt{2}}\left(d^cd^{c*}+d'^cd'^{c*}\right)
-\tfrac{1}{6\sqrt{2}}\big(ee^*+e'e'^*\big)+\tfrac{1}{3\sqrt{2}}\big(e^ce^{c*}+e'^ce'^{c*}\big)\nonumber\\
&\quad-\tfrac{1}{6\sqrt{2}}\big(\nu\nu^*+\nu'\nu'^*\big)+\tfrac{1}{3\sqrt{2}}\nu'^c\nu'^{c*}-\tfrac{1}{6\sqrt{2}}\big(\nu^c\nu^{c*}+nn^*\big)\nonumber\,,\\[3mm]
x_2 &\simeq \tfrac{1}{2\sqrt6}d^cd^{c*}-\tfrac{1}{2\sqrt6}d'^cd'^{c*}
-\tfrac{1}{2\sqrt6}ee^*+\tfrac{1}{2\sqrt6}e'e'^*-\tfrac{1}{2\sqrt6}\nu\nu^*+\tfrac{1}{2\sqrt6}\nu'\nu'^*+\tfrac{1}{2\sqrt6}\nu^c\nu^{c*}-\tfrac{1}{2\sqrt6}nn^*\nonumber\,,\\[3mm]
X_3 &\simeq \tfrac{1}{2\sqrt3}\left(d^cd'^{c*}+ee'^*+\nu\nu'^*+n\nu^{c*}\right)\nonumber\,,\\[3mm]
y_1 &\simeq -\tfrac{1}{6\sqrt2}\big(ee^*+e'e'^*\big)-\tfrac{\sqrt2}{3}e^ce^{c*}+\tfrac{1}{3\sqrt2}e'^ce'^{c*}
-\tfrac{1}{6\sqrt2}\big(\nu\nu^*+\nu'\nu'^*\big)+\tfrac{1}{3\sqrt2}\nu'^c\nu'^{c*}+\tfrac{1}{3\sqrt2}\nu^c\nu^{c*}+\tfrac{1}{3\sqrt2}nn^*\nonumber\,,\\[3mm]
y_2 &\simeq \tfrac{1}{2\sqrt6}ee^*-\tfrac{1}{2\sqrt6}e'e'^*+\tfrac{1}{2\sqrt6}\nu\nu^*-\tfrac{1}{2\sqrt6}\nu'\nu'^*+\tfrac{1}{\sqrt6}\nu^c\nu^{c*}-\tfrac{1}{\sqrt6}nn^*\nonumber\,,\\[3mm]
Y_3 &\simeq \tfrac{1}{2\sqrt3}\left(ee'^*+\nu\nu'^*\right)-\tfrac{1}{\sqrt3}\nu^cn^*\nonumber\,,\\[3mm]
z &\simeq \tfrac{1}{6\sqrt2}\left(uu^*+dd^*\right)-\tfrac{1}{3\sqrt2}d'd'^*
+\tfrac{1}{6\sqrt2}\big(ee^*+e'e'^*\big)-\tfrac{1}{3\sqrt2}e^ce^{c*}+\tfrac{1}{6\sqrt2}e'^ce'^{c*}\nonumber\\
&\quad+\tfrac{1}{6\sqrt2}\big(\nu\nu^*+\nu'\nu'^*\big)+\tfrac{1}{6\sqrt2}\nu'^c\nu'^{c*}-\tfrac{1}{3\sqrt2}\big(\nu^c\nu^{c*}+nn^*\big)\,.
    \label{eq:VEV-definitions-650}
\end{align}
}
\endgroup
\noindent
The above states are described as elements of $X^{i}{}_{j}$ using the basis of the $27$ from Eqs.~\eqref{eq:27-breakdown-SM} and \eqref{eq:27-breakdown-SM2} with suppressed color indices summed over. As usual, the overall sign of each real field and the phase of each complex field are conventional.

Using the above $CL$ basis, we identify the $G_{331}$ singlets as those SM-singlets that reside in trinification irreps $(1,1,1)$ and $(1,1,8)$ of~\cref{tab:650SMSinglets}.
Their complete characterization is given in~\cref{tab:singletsG331-650}, making use of $CL$ parity, the Weyl element $W_{2}^{R}$, and $R'$-charge as distinguishing features.

\begin{table}[H]
\centering
\renewcommand{\arraystretch}{1.2}
\begin{tabular}{lccccccccccccc}
\hline
 & $s$ & $a$ & $x_1$ & $x_2$ & $\operatorname{Re}(X_3)$ & $\operatorname{Im}(X_3)$ & $X_3$\\
\hline
$\mathbb{Z}_2^{CL}$ & $1$ &  $-1$ & $1$ &$1$ & $1$ & $-1$ & $/$\\
$W_2^R$ & $1$ & $1$& $1$ & $-1$ & $1$ & $-1$ & $/$ \\
$R'$ & $0$ & $0$& $0$ & $0$ & $/$ & $/$ & $-1$ \\
$\mathbf{1}_{SU(2)_R}$ & yes & yes  & no  & no  & no & no & no \\
$\mathbf{1}_{SU(2)_{R'}}$ & yes & yes  & yes  & no  & no & no & no \\
\hline
\end{tabular}
\caption{
Characterization of the six singlet directions of $G_{331}$.
It is important to note that, unlike the other singlets, the
complex state $X_3$ is not an eigenstate of either
$\mathbb{Z}_2^{CL}$ or $W_2^R$. Indeed, under both transformations,
$X_3$ is exchanged with its complex conjugate $X_3^*$.
This is the reason why we display its real and imaginary
components separately. In the chosen convention,
$X_3$ carries the charge $R'=-1$, while its complex conjugate
$X_3^*$ carries the opposite charge. The last two rows indicate
whether a given state is also a singlet under the
$SU(2)_i$ subgroups. Finally, the combination
$\frac{1}{2}x_1+\frac{\sqrt{3}}{2}x_2$ is a singlet under
$SU(2)_R$.
}
\label{tab:singletsG331-650}
\end{table}

We now recompute the scalar potential $V_{650}$ from Eq.~\eqref{eq:potential-650} when all $G_{331}$ singlets of \cref{tab:singletsG331-650} are engaged. The quadratic mass term becomes
\begin{align}
    \label{eq:normalization-650}
    \mathrm{Tr}(\mathbf{X}^{2})&= \frac{1}{2}\left(s^2+a^2+x_1^2+x_2^2+2\,|X_3|^2 \right),
\end{align}
the two cubic invariants take the form 
{\small
\begin{align}
    \mathrm{Tr}(\mathbf{X}^3)&= 
        \tfrac{a^2 s}{4\sqrt{3}}
        -\tfrac{s^3}{12\sqrt{3}}
        +s\left(
        \tfrac{x_1^2}{4\sqrt{3}}
        +\tfrac{x_2^2}{4\sqrt{3}}
        +\tfrac{|X_3|^2}{2\sqrt{3}}
        \right)
        +\tfrac{x_1^3}{12\sqrt{2}}
        +x_1\left(
        -\tfrac{x_2^2}{4\sqrt{2}}
        -\tfrac{|X_3|^2}{2\sqrt{2}}
        \right), \\[3pt]
    X^i_{\; l} X^j_{\; m}X^k_{\; n} d^{lmn} d_{ijk} &=
        \tfrac{5 a^2 s}{2\sqrt{3}}
        -\tfrac{5 s^3}{6\sqrt{3}}
        +s\left(
        -\tfrac{2x_1^2}{\sqrt{3}}
        -\tfrac{2x_2^2}{\sqrt{3}}
        -\tfrac{4|X_3|^2}{\sqrt{3}}
        \right)
        +\tfrac{x_1^3}{3\sqrt{2}}
        +x_1\left(
        -\tfrac{x_2^2}{\sqrt{2}}
        -\sqrt{2}\,|X_3|^2
        \right),
\end{align}
}
while the quartics become
\begin{align}
    (\mathrm{Tr}\,\mathbf{X}^{2})^{2} &= 
        \tfrac{1}{4}\left(s^2+a^2+x_1^2+x_2^2+2\,|X_3|^2 \right)^2, 
        \\[6pt]
    \mathrm{Tr}(\mathbf{X}^4)&=
        \tfrac{a^4}{72}
        +a^2\left(\tfrac{s^2}{36}+\tfrac{x_1^2}{12}+\tfrac{x_2^2}{12}+\tfrac{|X_3|^2}{6}\right)
        +\tfrac{s^4}{72}
        +s^2\left(\tfrac{x_1^2}{36}+\tfrac{x_2^2}{36}+\tfrac{|X_3|^2}{18}\right) 
        \notag \\
        & \quad 
        +s\left[\tfrac{x_1^3}{18\sqrt{6}}
        +x_1\left(-\tfrac{x_2^2}{6\sqrt{6}}-\tfrac{|X_3|^2}{3\sqrt{6}}\right)\right]
        +\tfrac{x_1^4}{48}
        +x_1^2\left(\tfrac{x_2^2}{24}+\tfrac{|X_3|^2}{12}\right)
        \notag \\
        & \quad
        +\tfrac{x_2^4}{48}
        +\tfrac{x_2^2|X_3|^2}{12}
        +\tfrac{|X_3|^4}{12}, \\[6pt]
    (\mathbf{X}^2)^k{}_{i}(\mathbf{X}^2)^l{}_{j}D^{ij}{}_{kl}&=
        \tfrac{7a^4}{72}
        +a^2\left(\tfrac{7s^2}{36}-\tfrac{x_1^2}{12}-\tfrac{x_2^2}{12}-\tfrac{|X_3|^2}{6}\right)
        +\tfrac{7s^4}{72}
        +s^2\left(\tfrac{7x_1^2}{36}+\tfrac{7x_2^2}{36}+\tfrac{7|X_3|^2}{18}\right)
        \notag \\
        & \quad
        +s\left[\tfrac{x_1^3}{18\sqrt{6}}
        +x_1\left(-\tfrac{x_2^2}{6\sqrt{6}}-\tfrac{|X_3|^2}{3\sqrt{6}}\right)\right]
        +\tfrac{5x_1^4}{48}
        +x_1^2\left(\tfrac{5x_2^2}{24}+\tfrac{5|X_3|^2}{12}\right) 
        \notag \\
        & \quad
        +\tfrac{5x_2^4}{48}
        +\tfrac{5x_2^2|X_3|^2}{12}
        +\tfrac{5|X_3|^4}{12}\,.
\end{align}
\begin{align}
    & X^i{}_{i'}X^j{}_{j'}X^k{}_{k'}X^l{}_{l'}D^{i'j'}{}_{kl}D^{k'l'}{}_{ij}
        =
        \notag \\
    & \qquad\qquad
        \tfrac{17a^4}{36}
        +a^2\left(\tfrac{17s^2}{18}-\tfrac{x_1^2}{2}-\tfrac{x_2^2}{2}-|X_3|^2\right)
        +\tfrac{17s^4}{36} 
        +s^2\left(\tfrac{35x_1^2}{18}+\tfrac{35x_2^2}{18}+\tfrac{35|X_3|^2}{9}\right)
        \notag \\
    & \qquad\qquad
        +s\Bigl[
        x_1\left(\tfrac{8}{3}\sqrt{\tfrac{2}{3}}\,x_2^2
        +\tfrac{16}{3}\sqrt{\tfrac{2}{3}}\,|X_3|^2\right)
        -\tfrac{8}{9}\sqrt{\tfrac{2}{3}}\,x_1^3
        \Bigr]
        +\tfrac{5x_1^4}{12}
        +x_1^2\left(\tfrac{5x_2^2}{6}+\tfrac{5|X_3|^2}{3}\right) 
        \notag \\
    & \qquad\qquad
        +\tfrac{5x_2^4}{12}
        +\tfrac{5x_2^2|X_3|^2}{3}
        +\tfrac{5|X_3|^4}{3}, 
        \\[6pt]
    & X^i{}_{l}X^j{}_{m}(\mathbf{X}^2)^k{}_{n}d^{lmn}d_{ijk} = 
        \notag \\
        & \qquad\qquad
        \tfrac{a^4}{18}
        +a^2\left(\tfrac{s^2}{9}-\tfrac{x_1^2}{12}-\tfrac{x_2^2}{12}-\tfrac{|X_3|^2}{6}\right)
        +\tfrac{s^4}{18}
        +s^2\left(-\tfrac{5x_1^2}{36}-\tfrac{5x_2^2}{36}-\tfrac{5|X_3|^2}{18}\right) 
        \notag \\
        & \qquad\qquad
        +s\left[
        x_1\left(\tfrac{x_2^2}{3\sqrt{6}}
        +\tfrac{1}{3}\sqrt{\tfrac{2}{3}}\,|X_3|^2\right)
        -\tfrac{x_1^3}{9\sqrt{6}}
        \right] .
\end{align}
Note that in the limit  $x_1,x_2,X_3\rightarrow 0$ the expressions reduce to the scalar potential of Eqs.~\eqref{eq:650-potential-sa1}--\eqref{eq:650-potential-sa3} given in~\cite{Babu:2023zsm}.

One might now be tempted to seek an explicit $331$ solution for the vacuum. Although such a solution would violate Michel's conjecture, since $G_{331}\subset G_{333}$ and is thus not a maximal isotropy group of the $650$, this does not necessarily preclude its existence, as argued in Section~\ref{sec:E6vacua}. There is, however, a more unambiguous problem: the $331$-singlets residing in the $650$, see~\cref{tab:singletsG331-650}, cannot remove the residual $U(1)$ stabilizer which is conjugate to $U(1)_{R'}$. Any solution with $G_{331}$ unbroken will thus also leave $G_{331}\times U(1)$ unbroken, and the rank of $E_{6}$ is preserved. There is one $331$ VEV with non-vanishing $R'$ charge, namely $X_{3}$, but it remains impotent.   
This can be understood in two equivalent ways:
\begin{enumerate}
    \item
        Under $SU(3)_R\to SU(2)_{R'}\times U(1)_K$ the adjoint branches as
        \begin{equation}
            \label{eq:adjdeco}
            8=1_0\oplus3_0\oplus2_{+1}\oplus2_{-1},
        \end{equation}
        where the subscripts denote the corresponding $U(1)_K$ charges, up to an overall normalization. Here, $K$ is the generator of $SU(3)_R$ commuting with $SU(2)_{R'}$, and is proportional to $t_X$, so that $U(1)_K\equiv U(1)_X$. The singlet $x_1$ is the $1_0$, while
        $b\equiv\bigl(x_2,\sqrt{2}\operatorname{Re}X_3,\sqrt{2}\operatorname{Im}X_3\bigr)$ forms the triplet $3_0$. But a triplet VEV 
        can only break $SU(2)_{R'}\to U(1)$, and thus cannot break rank and $R'$-charge is preserved (up to conjugation in $SU(2)_{R'}$). 
    \item 
        The group $SU(2)_{R'}$ commutes with the SM, so it maps the space of SM-singlets into itself (not trivially). Since it is part of $E_6$, it is a symmetry of the scalar potential, which therefore depends on the triplet $b$ only through $|b|^2$. This gauge redundancy can be used to orient $b$ along the $x_2$ direction without loss of generality, i.e. to set $X_3=0$. The non-vanishing VEVs are then $s$, $a$, $x_1$ and $x_2$, all of which have vanishing $R'$ charge.
\end{enumerate}

The breaking of charge $R'$, or more generally of rank, in the $331$ context thus requires another representation. 

\subsection{The adjoint potential}
\label{sec:E6based331adj}

In order to break directly to $G_{331}$, including the $R'$ charge, we have to add a new scalar representation alongside the representation $650$. Since this representation should introduce new $331$-singlets, the only non-trivial possibilities of dimension smaller than $1000$ are the adjoint $78$ or another $650$. Indeed, the other $E_{6}$ representations $27$, $351$ and $351'$ do not contain any $SU(3)_C\times SU(3)_L$ singlets, as can be seen from their $E_{6}\to G_{333}$ decompositions, cf.~e.g.~\cite{SLANSKY19811}.

The most economical choice is to add an adjoint $78$. Indeed, as noted in~\cite{Babu:2024ecl}, the one-loop beta function coefficient $\mathcal{B}$ for the gauge coupling can be written as a function of the number of copies $N_R$ of various scalar representations $R$ as follows (the presence of three families of Weyl fermions in the $27$ is already taken into account):
\begin{equation}
    \mathcal{B}=-38+N_{27}+2N_{78}+25N_{351}+28N_{351'}+25 N_{650}+160 N_{1728}+135N_{2430}.
\end{equation}
Comparing the coefficients, the $78$ is indeed a much smaller representation than $650$ according to this measure, and thus clearly the preferred choice.

The adjoint can be written as a matrix $Y^i{}_{j}\equiv 78$
and can be expanded as a linear combination of $E_6$ generators $t_{A}$:
\begin{align}
    Y^i{}_{j} &= Y_A (t_A)^i{}_{j},
\end{align}
where the index $A=1,\dots,78$, and for a Hermitian basis $t_A$ the coefficients $Y_A$ are real. Notice that the adjoint has the same index structure as the $650$, but with different entries engaged.

As noted in~\cite{Babu:2023zsm}, the adjoint contains 5 SM-singlets:
\begin{align}
        \sqrt{2}t^8_L, &&
        \sqrt{2}t^3_R, &&
        \sqrt{2}t^8_R, &&
        t^6_R+i\,t^7_R, &&
        t^6_R-i\,t^7_R.
        \label{eq:basis-trinification}
\end{align}
Refs.~\cite{Babu:2015psa,Susic:2014wpe} use a different choice of basis, since they adapt it to the $SU(5)$ subgroup, while the basis above is instead adapted to trinification, as was the case in~\cite{BUCCELLA1987115}. 

Given the decomposition of the adjoint into trinification irreps 
in Eq.~\eqref{eq:78-decompose-333}, it is clear that only the $4$ SM-singlets in the $333$-irrep $(1,1,8)$ are $331$ singlets. 
For our purposes it is convenient to write them in a basis adapted to $CL$ parity, following a procedure analogous
to the $650$ case. We define
\begin{align}
        v_1&\simeq 
        \tfrac{i}{2\sqrt6}
        \left(
        -d^c d^{\prime c*}
        +d^{\prime c} d^{c*}
        +e e^{\prime *}
        -e' e^{*}
        +\nu \nu^{\prime *}
        -\nu' \nu^{*}
        -\nu^c n^{*}
        +n \nu^{c*}
        \right),
        \notag\\[2mm]
    v_2&\simeq
        \tfrac{1}{2\sqrt6}
        \left(
        -d^c d^{c*}
        +d^{\prime c} d^{\prime c*}
        -e e^{*}
        +e' e^{\prime *}
        -\nu \nu^{*}
        +\nu' \nu^{\prime *}
        +\nu^c \nu^{c*}
        -n n^{*}
        \right),
        \notag\\[2mm]
    v_3&\simeq
        \tfrac{1}{6\sqrt2}
        \left(
        -2u^c u^{c*}
        +d^c d^{c*}
        +d^{\prime c} d^{\prime c*}
        -e e^{*}
        -e' e^{\prime *}
        \right.
        \notag\\
        &\left.
        \qquad
        +2e^c e^{c*}
        +2e^{\prime c} e^{\prime c*}
        -\nu \nu^{*}
        -\nu' \nu^{\prime *}
        +2\nu^{\prime c} \nu^{\prime c*}
        -\nu^c \nu^{c*}
        -n n^{*}
        \right),
        \notag\\[2mm]
    v_4&\simeq
        \tfrac{1}{2\sqrt6}
        \left(
        -d^c d^{\prime c*}
        -d^{\prime c} d^{c*}
        +e e^{\prime *}
        +e' e^{*}
        \right.
        \left.
        +\nu \nu^{\prime *}
        +\nu' \nu^{*}
        +\nu^c n^{*}
        +n \nu^{c*}
        \right)\,,
        \label{eq:VEV-definitions-78}
\end{align}
whose characterization under discrete symmetries is provided in~\cref{tab:singletsG331-78}. Given these definitions, the adjoint can be expanded in terms of the trinification basis of Eq.~\eqref{eq:basis-trinification} as
\begin{align}
    \mathbf{Y} &= 
        \tfrac{1}{\sqrt{6}}\,v_{1}\,t_{R}^{7}
        +\tfrac{1}{2\sqrt{6}}\,(-v_{2}+\sqrt{3}v_{3})\,t_{R}^{3}
        +\tfrac{1}{2\sqrt{6}}\,(\sqrt{3}v_{2}+v_{3})\,t_{R}^{8}
        +\tfrac{1}{\sqrt{6}}\,v_{4}\,t_{R}^{6},
\end{align}
which yields the canonical normalization of the quadratic term:
\begin{align}
    \mathrm{Tr}(\mathbf{Y}^2) &=
        \tfrac{1}{2}(v_{1}^{2}+v_{2}^{2}+v_{3}^{2}+v_{4}^{2}).
        \label{eq:normalization-78}
\end{align}

The renormalizable potential for the adjoint representation is well-known from the result for Casimir invariants, see e.g.~\cite{SLANSKY19811}.
In particular, there is one linearly independent quadratic invariant, one linearly independent quartic invariant, and no cubic invariant. The
potential is thus taken to be 
\begin{align}
    \label{eq:potential-78}
     V_{78}(\mathbf{Y})&= M^2_Y\, \operatorname{Tr}(\mathbf{Y}^2)+\lambda_Y\, (\operatorname{Tr}(\mathbf{Y}^2))^2,
\end{align}
with its explicit form in the $v_{i}$ variables straightforwardly obtained by considering Eq.~\eqref{eq:normalization-78}.

\begin{table}[htb]
\centering
\begin{tabular}{c c c c c}
\toprule
    & $v_1$ & $v_2$ & $v_3$ & $v_4$ \\
\midrule
    $\mathbb{Z}^{CL}_2$ & $+1$ & $-1$ & $-1$ & $-1$ \\
    $W_2^R$ & $-1$ & $-1$ & $+1$ & $+1$ \\
    $SU(2)_{R'}$ & $3$ & $3$ & $1$ & $3$ \\
\bottomrule
\end{tabular}
\caption{The characterization of $G_{331}$-singlets in the adjoint: the $CL$ and Weyl-element charges, as well as 
the $SU(2)_{R'}$ irrep they belong to.}
\label{tab:singletsG331-78}
\end{table}

While an adjoint cannot break rank on its own, and thus $U(1)_{R'}$ remains unbroken as was the case for the $650$ in \cref{sec:E6based331warmup}, we shall see that a combined potential with both the $650$ and the $78$ can.

\subsection{Combined potential: $78 + 650$}
\label{sec:E6based331combined}

Finally we can consider the combined renormalizable potential of the scalar sector $78+ 650$. It can be split into sectors via
\begin{align}
\label{eq:fullpotential}
    V(\mathbf{X},\mathbf{Y}) &= 
        V_{650}(\mathbf{X}) + V_{78}(\mathbf{Y}) + V_{\text{mix}}(\mathbf{X},\mathbf{Y}),
\end{align}
where $V_{650}$ and $V_{78}$ have already been given in Eqs.~\eqref{eq:potential-650} and \eqref{eq:potential-78}, respectively.

To determine the mixed part $V_{\text{mix}}$, we count the number of linearly independent invariants using the package \texttt{LiE}~\cite{vanLeeuwen1992}. We are interested in invariants of type $78^{(n)}\times 650^{(m)}$, with superscripts denoting the field powers, 
where both representations are involved and the degree of the invariant polynomial is at most $4$, i.e.~$n,m\geq 1$ and $n+m\leq 4$. The counting is given in Table~\ref{tab:counting-Vmix}.

\begin{table}[htb]
    \centering
    \begin{tabular}{lll}
    \toprule
        invariant type & degree & contractions \\
    \midrule
         $78^{(2)}\times 650^{(1)}$&$3$& $1$  \\
         $78^{(1)}\times 650^{(2)}$&$3$& $1$  \\
         $78^{(3)}\times 650^{(1)}$&$4$& $1$  \\
         $78^{(2)}\times 650^{(2)}$&$4$& $4$  \\
         $78^{(1)}\times 650^{(3)}$&$4$& $2$  \\
    \bottomrule
    \end{tabular}
    \caption{The number of independent contractions (invariants) of each type in $V_{\text{mix}}$.}
    \label{tab:counting-Vmix}
\end{table}

\noindent
Finding the required number of linearly independent invariants of each type, the mixed potential terms are written as
\begin{align}
     V_{\text{mix}}(\mathbf{X},\mathbf{Y}) &=
        m_1'\, \mathrm{Tr}(\mathbf{Y}^2\mathbf{X})+m_2' \,\mathrm{Tr}(\mathbf{Y}\mathbf{X}^2)
        \notag\\
        &\quad 
        +\kappa \,\mathrm{Tr}(\mathbf{Y}^3\mathbf{X})
        \notag\\ 
        &\quad
        +\rho_1\,\mathrm{Tr}(\mathbf{X}^2) \mathrm{Tr}(\mathbf{Y}^2)+\rho_2\,\mathrm{Tr}(\mathbf{X}^2\mathbf{Y}^2)+\rho_3\,\mathrm{Tr}((\mathbf{X}\mathbf{Y})^2)+\rho_4(XY)^k{}_i\,(XY)^l{}_j\,D^{ij}{}_{kl}
        \notag\\
        & \quad
        +\zeta_1\,\mathrm{Tr}(\mathbf{X}^3\mathbf{Y})+\zeta_2\,D^{ij}{}_{kl}\,(X^2)^k{}_i\,(XY)^l{}_j.
    \label{eq:potential-mix}
\end{align}

Restricting ourselves to $G_{331}$ singlets, the cubic invariants take the explicit form
{\footnotesize
\begin{align}
    \mathrm{Tr}(\mathbf{Y}^2\mathbf{X})&=
        -\frac{v_1v_3}{6}\operatorname{Im}(X_3)
        -\frac{v_3v_4}{6}\operatorname{Re}(X_3)
        +
        v_4^2
        \left(
        \frac{s}{12\sqrt3}
        -\frac{x_1}{12\sqrt2}
        \right)
        \notag \\
        & \quad
        + v_3^2
        \left(
        \frac{s}{12\sqrt3}
        +\frac{x_1}{12\sqrt2}
        \right)
        -\frac{v_2v_3x_2}{6\sqrt2}
        +
        \frac{s}{12\sqrt3}
        \left(v_1^2+v_2^2\right)
        -\frac{x_1}{12\sqrt2}
        \left(v_1^2+v_2^2\right)\,,
        \\[3mm]
    \mathrm{Tr}(\mathbf{Y}\mathbf{X}^2)& = 
        a\left(
        \frac{v_1}{3\sqrt2}\operatorname{Im}(X_3)
        +\frac{v_4}{3\sqrt2}\operatorname{Re}(X_3)
        +\frac{v_3x_1}{6}
        + \frac{v_2x_2}{6}
        \right).
\end{align}
}

\noindent
For the quartic invariants, the $\kappa$ invariant is
{\small
\begin{align}
     \operatorname{Tr}(\mathbf{Y}^3 \mathbf{X})& = 
        \frac{a v_3}{24\sqrt2}
        \left(
        -v_1^2
        -v_2^2
        +\frac{v_3^2}{3}
        -v_4^2
        \right), 
\end{align}
}

\noindent
the four independent $\rho$-invariants are 
{\footnotesize
\begingroup
\allowdisplaybreaks
\begin{align}
    \operatorname{Tr}(\mathbf{X}^2)\operatorname{Tr}(\mathbf{Y}^2) &=
        \tfrac{1}{4}
        \left(
        v_1^2+v_2^2+v_3^2+v_4^2
        \right)
        \left(
        a^2
        +2\operatorname{Im}(X_3)^2
        +2\operatorname{Re}(X_3)^2
        +s^2+x_1^2+x_2^2
        \right),
        \\[3mm]
    \operatorname{Tr}(\mathbf{X}^2 \mathbf{Y}^2)=& 
        \tfrac{1}{432}\Bigl[
        6a^2\left(v_1^2+v_2^2+v_3^2+v_4^2\right)
        +3\Bigl(
        2\operatorname{Im}(X_3)^2\left(3v_1^2+3v_2^2+v_3^2+3v_4^2\right)
        +4\sqrt{2}\operatorname{Im}(X_3)v_1v_3x_1
        \notag\\
        &\qquad
        +v_3^2\left(2\operatorname{Re}(X_3)^2+3x_1^2+x_2^2\right)
        +\left(v_1^2+v_2^2+v_4^2\right)
        \left(6\operatorname{Re}(X_3)^2+x_1^2+3x_2^2\right)
        \notag\\
        &\qquad
        +4v_3x_1\left(\sqrt{2}\operatorname{Re}(X_3)v_4+v_2x_2\right)
        \Bigr)
        -2\sqrt{3}s\Big(
        4v_3\operatorname{Im}(X_3)v_1
        +4v_3\operatorname{Re}(X_3)v_4
        \notag\\
        &\qquad\qquad
        +2\sqrt{2}v_2v_3x_2 +\sqrt{2}\left(v_1^2+v_2^2-v_3^2+v_4^2\right)x_1
        \Big)
        +2s^2\left(v_1^2+v_2^2+v_3^2+v_4^2\right)
        \Bigr],
\end{align}
\begin{align}
    \operatorname{Tr}((\mathbf{X}\mathbf{Y})^2) &=
        \tfrac{1}{432}\Bigl[
        6a^2\left(v_1^2+v_2^2+v_3^2+v_4^2\right)
        +3\Bigl(
        2\operatorname{Im}(X_3)^2\left(3v_1^2-3v_2^2+v_3^2-3v_4^2\right)
        \notag\\
        &\qquad
        +4\operatorname{Im}(X_3)v_1\left(6\operatorname{Re}(X_3)v_4+\sqrt{2}v_3x_1+3\sqrt{2}v_2x_2\right)
        \notag\\
        &\qquad
        +2\operatorname{Re}(X_3)^2\left(-3v_1^2-3v_2^2+v_3^2+3v_4^2\right)
        +4\sqrt{2}\operatorname{Re}(X_3)v_4\left(v_3x_1+3v_2x_2\right)
        \notag\\
        &\qquad
        +v_4^2\left(x_1^2-3x_2^2\right)+v_1^2x_1^2+v_2^2x_1^2+3v_3^2x_1^2
        +4v_2v_3x_1x_2-3v_1^2x_2^2+3v_2^2x_2^2+v_3^2x_2^2
        \Bigr)
        \notag\\
        &\qquad
        -2\sqrt{3}s\Bigl(
        2v_3\left(2\operatorname{Im}(X_3)v_1+2\operatorname{Re}(X_3)v_4+\sqrt{2}v_2x_2\right)
        \notag\\
        &\qquad
        +\sqrt{2}\left(v_1^2+v_2^2-v_3^2+v_4^2\right)x_1
        \Bigr)
        +2s^2\left(v_1^2+v_2^2+v_3^2+v_4^2\right)
        \Bigr], 
        \\[3mm]
    (XY)^k{}_i\,(XY)^l{}_j\,D^{ij}{}_{kl} &= 
        \tfrac{1}{432}\Bigl[
        6a^2\left(v_1^2+v_2^2+v_3^2+v_4^2\right)
        \notag\\
        &\quad
        -v_3^2\left(30\operatorname{Im}(X_3)^2+30\operatorname{Re}(X_3)^2+10s^2+10\sqrt{6}sx_1+9x_1^2+15x_2^2\right)
        \notag\\
        &\qquad
        -\left(v_1^2+v_2^2+v_4^2\right)\left(18\operatorname{Im}(X_3)^2+18\operatorname{Re}(X_3)^2+10s^2-10\sqrt{6}sx_1+15x_1^2+9x_2^2\right)
        \notag\\
        &\qquad
        +4v_3\Bigl(
        \operatorname{Im}(X_3)v_1\left(10\sqrt{3}s+3\sqrt{2}x_1\right)
        +\operatorname{Re}(X_3)v_4\left(10\sqrt{3}s+3\sqrt{2}x_1\right)
        \notag\\
        &\qquad\qquad
        +v_2x_2\left(5\sqrt{6}s+3x_1\right)
        \Bigr)
        \Bigr],
\end{align}
\endgroup
}

\noindent
while the two $\zeta$-invariants are
{\footnotesize
\begingroup
\allowdisplaybreaks
\begin{align}
    \operatorname{Tr}(\mathbf{X}^3\mathbf{Y}) &=
        a\biggl(
        -\frac{v_3}{12\sqrt2}
        \left(
        \operatorname{Im}(X_3)^2+\operatorname{Re}(X_3)^2
        \right)
        \notag\\
        &\qquad
        +\frac{s v_1}{6\sqrt6}\operatorname{Im}(X_3)
        -\frac{v_1x_1}{12}\operatorname{Im}(X_3)
        +\frac{s v_4}{6\sqrt6}\operatorname{Re}(X_3)
        -\frac{v_4x_1}{12}\operatorname{Re}(X_3)
        \notag\\
        &\qquad
        +\frac{s v_3x_1}{12\sqrt3}
        +\frac{s v_2x_2}{12\sqrt3}
        +\frac{v_3x_1^2}{24\sqrt2}
        -\frac{v_2x_1x_2}{12\sqrt2}
        -\frac{v_3x_2^2}{24\sqrt2}
        \biggr), 
        \\[3mm]
    D^{ij}{}_{kl}(X^2)^k{}_i(XY)^l{}_j &=
        a\bigg(
        \frac{v_3}{4\sqrt2}
        \left(
        \operatorname{Im}(X_3)^2
        +\operatorname{Re}(X_3)^2
        \right)
        \notag\\
        &\qquad
        -\frac{s v_1}{6\sqrt6}\operatorname{Im}(X_3)
        +\frac{v_1x_1}{4}\operatorname{Im}(X_3)
        -\frac{s v_4}{6\sqrt6}\operatorname{Re}(X_3)
        +\frac{v_4x_1}{4}\operatorname{Re}(X_3)
        \notag\\
        &\qquad
        -\frac{s v_3x_1}{12\sqrt3}
        -\frac{s v_2x_2}{12\sqrt3}
        -\frac{v_3x_1^2}{8\sqrt2}
        +\frac{v_2x_1x_2}{4\sqrt2}
        +\frac{v_3x_2^2}{8\sqrt2}
        \bigg).
\end{align}
\endgroup
}

\subsection{Gauge boson masses}
\label{sec:E6based331massbosons}

Before studying the potential found in Section~\ref{sec:E6based331combined},
we first make a digression into gauge boson masses to better understand the patterns of symmetry breaking. 

We start by fixing the coefficients in front of the kinetic terms for scalars: 
\begin{align}
    \mathcal{L}_{\text{kin}} &= \mathrm{Tr}\left[(D_{\mu}\mathbf{X})^\dagger\,(D^{\mu}\mathbf{X})\right]
    +
    \mathrm{Tr}\left[(D_{\mu}\mathbf{Y})^\dagger\,(D^{\mu}\mathbf{Y})\right].
    \label{eq:kinetic-term}
\end{align}
This obvious choice makes the $331$-singlet states of Tables~\ref{tab:singletsG331-650} and \ref{tab:singletsG331-78}  canonically normalized, see Eqs.~\eqref{eq:normalization-650} and \eqref{eq:normalization-78}.
Expanding the covariant derivatives via $D_{\mu}=\partial_{\mu}-ig\,A_{\mu a}\hat{t}_{a}$ in Eq.~\eqref{eq:kinetic-term} and inserting only the aforementioned $331$ VEV states, the gauge boson mass-squares are computed in the standard way:
\begin{align}
    (M^{2}_{G})_{ab}&= g^{2}
        \left[\hat{t}_{a}\langle X\rangle\right]^{*}\!{}_{i}{}^{j}
        \,\left[\hat{t}_{b} \langle X\rangle \right]^{i}{}_{j}
        + g^2
        \left[\hat{t}_{a}\langle Y\rangle\right]^{*}\!{}_{i}{}^{j}
        \,\left[\hat{t}_{b} \langle Y\rangle \right]^{i}{}_{j}
    \;+\; (a \leftrightarrow b),  
    \label{eq:masses-gauge-general}
\end{align}
where \hbox{$(a\leftrightarrow b)$} implies we add all prior terms in the expression with indices $a$ and $b$ exchanged, leading to a symmetric mass matrix $M^{2}_{G}$, and $\langle X\rangle,\langle Y\rangle$ denote the vacuum expectation values of the $650$ and $78$. The generator action $\hat{t}_{a}$ on both irreps is the commutator:
\begin{align}
    \left[\hat{t}_{a} X \right]^{i}{}_{j}&= [t_{a},\mathbf{X}]^{i}{}_{j} 
        = t_{a}{}^{i}{}_{k} \; X^{k}{}_{j} - X^{i}{}_{k} \; t_{a}{}^{k}{}_{j},\\
     \left[\hat{t}_{a} Y \right]^{i}{}_{j}&= [t_{a},\mathbf{Y}]^{i}{}_{j} 
        = t_{a}{}^{i}{}_{k} \; Y^{k}{}_{j} - Y^{i}{}_{k} \; t_{a}{}^{k}{}_{j}.
\end{align}

The gauge masses will organize according to $G_{331}$ irreps as shown in Table~\ref{tab:masses-gauge}. The full expressions for their mass-squared matrices are given below in Eqs.~\eqref{eq:mass-gauge-810}--\eqref{eq:mass-gauge-end}, while simplified expressions in the $CL$-preserving limit and the gauge choice $X_{3}=0$ are given in the table itself. The limiting case will be relevant in Section~\ref{sec:E6based331combinedvacuum}.

\begin{table}[htb]
    \centering
    \begin{tabular}{llll}
        \toprule
            irrep&$\mathbb{R}/\mathbb{C}$&$\#$&$M^{2}_G/g^2$ in the $CL$ parity limit\\
        \midrule
            $(8,1,0)$ & $\mathbb{R}$ & $1$ & $0$ \\
            $(1,8,0)$ & $\mathbb{R}$ & $1$ & $0$ \\
            $(1,1,0)$ & $\mathbb{R}$ & $4$ & $0,\ v_{1}^{2},\ x_{2}^2,\ v_{1}^{2}+x_{2}^{2}$ \\
            $(1,1,+1)$ & $\mathbb{C}$ & $2$ & $\tfrac{1}{4}v_{1}^2 + \tfrac{1}{4}(\sqrt{3}x_{1}\pm x_{2})^2$ \\
            $(3,\bar{3},-\tfrac{2}{3})$ & $\mathbb{C}$ & $1$ & $\tfrac{1}{9}(\sqrt{3}s+\sqrt{2}x_{1})^2+\tfrac{1}{3} x_{2}^2$ \\
            $(3,\bar{3},+\tfrac{1}{3})$ & $\mathbb{C}$ & $2$ & $\tfrac{1}{4}v_{1}^2 + \tfrac{1}{12}(\sqrt{3}x_{1}\pm x_{2})^2+\tfrac{1}{18}(\sqrt{6}s-x_{1}\pm\sqrt{3}x_{2})^2$ \\
        \bottomrule
    \end{tabular}
    \caption{
    The list of gauge bosons organized into irreps $R$ under $G_{331}$.
    For each irrep we specify whether it is real/complex, its multiplicity $\#$ and its squared mass $M^2_{R_G}$ in the limit where $CL$ parity is preserved.
    }
    \label{tab:masses-gauge}
\end{table}

\noindent
The general $G_{331}$ gauge boson mass-squared matrices are as follows:
\begin{align}
    M^2_{(8,1,0)_{G}} &= 0, \label{eq:mass-gauge-810}  \\[2mm]
    M^2_{(1,8,0)_{G}} &= 0, \label{eq:mass-gauge-180}
        \\[2mm]
    M^2_{(1,1,0)_G} &= g^2
        \MATS{
         0 & 0 & 0 & 0\\[2mm]
            0 & 2|X_3|^2+v_1^2+v_4^2 & \sqrt2\,x_2\,\mathrm{Re}X_3+v_2v_4 & \sqrt2\,x_2\,\mathrm{Im}X_3+v_1v_2\\
            0 & \sqrt2\,x_2\,\mathrm{Re}X_3+v_2v_4 & x_2^2+2\,(\mathrm{Im}X_3)^2+v_1^2+v_2^2 & -2\,\mathrm{Re}X_3\,\mathrm{Im}X_3-v_1v_4\\
            0 & \sqrt2\,x_2\,\mathrm{Im}X_3+v_1v_2 & -2\,\mathrm{Re}X_3\,\mathrm{Im}X_3-v_1v_4 & x_2^2+2\,(\mathrm{Re}X_3)^2+v_2^2+v_4^2
        }, \label{eq:mass-gauge-110}
        \\[2mm]
    M^2_{(1,1,+1)_{G}} &= 
        \frac{g^{2}}{4} 
            \MATS{
            \mathcal{A}_{1}-2\sqrt3\,(x_1x_2+v_2v_3) &
            -2\sqrt3\,\big[\sqrt2\,x_1X_3^*+(v_4-i\,v_1)\,v_3\big]\\[2pt]
            -2\sqrt3\,\big[\sqrt2\,x_1X_3+(v_4+i\,v_1)\,v_3\big] &
            \mathcal{A}_{1}+2\sqrt3\,(x_1x_2+v_2v_3)
            }, \label{eq:mass-gauge-111}
        \\[2mm]
    M^2_{(3,\bar{3},-\frac{2}{3})_G} &= \frac{g^2}{9}
        \Big[3s^2+2\sqrt6\,s\,x_1+2x_1^2+3a^2+3x_2^2+6|X_3|^2+3v_3^2\Big],
        \label{eq:mass-gauge-33b23b}
    \\[2mm]
    M^2_{(3,\bar{3},+\tfrac{1}{3})_G} &=
        \frac{g^2}{36} \scalebox{0.9}{$\MATS{
            \mathcal{A}_{2}+2\,\big[(6\sqrt2\,s+\sqrt3\,x_1)\,x_2-3\sqrt3\,v_2v_3\big] &
            2\,\big[(12s+\sqrt6\,x_1)\,X_3-3\sqrt3\,(v_4+i\,v_1)\,v_3\big]\\[2pt]
            2\,\big[(12s+\sqrt6\,x_1)\,X_3^*-3\sqrt3\,(v_4-i\,v_1)\,v_3\big] &
            \mathcal{A}_{2}-2\,\big[(6\sqrt2\,s+\sqrt3\,x_1)\,x_2-3\sqrt3\,v_2v_3\big]
        }$},
        \label{eq:mass-gauge-33b13}
\end{align}
where we defined the quantities
\begin{align}
    \mathcal{A}_{1} &:= 3x_1^2+x_2^2+2|X_3|^2+v_1^2+v_2^2+v_4^2+3v_3^2,\\
    \mathcal{A}_{2} &:= 12s^2-4\sqrt{6}\,s\,x_1+11x_1^2+12a^2+9x_2^2+18|X_3|^2+9\,(v_1^2+v_2^2+v_4^2)+3v_3^2.
        \label{eq:mass-gauge-end}
\end{align}
The row-bases for the matrices specified by $E_{6}$ generators are
\begin{align}
    (1,1,0)_G: &\qquad \{
        \tfrac{\sqrt{3}}{2} t_{R}^{3} + \tfrac{1}{2} t_{R}^{8}, \ 
        \tfrac{1}{2} t_{R}^{3} - \tfrac{\sqrt{3}}{2} t_{R}^{8},\ 
        t_R^{6},\  t_R^{7}
        \},\\
    (1,1,+1)_G: &\qquad \{t_{R}^{1}+i t_{R}^{2},\ t_{R}^{4}+i t_{R}^{5}\},\\
    (3,\bar{3},+\tfrac{1}{3})_G: &\qquad \{t^{\alpha}{}_{a2},\ t^{\alpha}{}_{a3}\},
\end{align}
where e.g.~$\alpha=a=1$ can be chosen for a representative within the irrep.

\noindent
The expressions show the following features:
\begin{itemize}[itemsep=0.0cm]
    \item The massless gauge bosons are $(8,1,0)$, $(1,8,0)$ and $(1,1,0)$ in Eqs.~\eqref{eq:mass-gauge-810}, \eqref{eq:mass-gauge-180} and \eqref{eq:mass-gauge-110}, indeed corresponding to the unbroken symmetry $SU(3)_C\times SU(3)_L\times U(1)_X$. In particular, the 
    mass matrix $M^{2}_{(1,1,0)_G}$ for a generic VEV configuration has one zero eigenvalue corresponding to the $U(1)_X$ gauge boson. The $U(1)_{R'}$ gauge boson is thus found to be massive even when $X_{3}=0$.
    \item In the limit where $CL$ parity is preserved, the mass matrices can be diagonalized and the resulting eigenvalues are given in Table~\ref{tab:masses-gauge}. From the eigenvalues of $(1,1,0)$ we see that VEVs $v_{1}$ and $x_{2}$ must be non-vanishing     
    in order for the rank of $E_{6}$ to be properly broken, demonstrating that both representations $78$ and $650$ are involved. Furthermore, preserving only the VEV $s$ as non-vanishing recovers the limit of trinification $G_{333}$ symmetry: 
    the massive gauge bosons consist of one $331$-irrep $(3,\bar{3},-\tfrac{2}{3})$ and two irreps $(3,\bar{3},+\tfrac{1}{3})$, all with the same squared mass $\tfrac{1}{3}g^2 s^2$, which form the $(3,\bar{3},\bar{3})$ massive gauge boson when $E_{6}$ breaks down to trinification.  
    \item The unbroken symmetry $G_{331}$ commutes with the $SU(2)_{R'}$ non-Abelian subgroup of $E_{6}$, and we shall see how this manifests in the gauge boson mass matrices. The VEVs $s$, $a$, $x_{1}$ and $v_{3}$ are $SU(2)_{R'}$-singlets, while the vectors
    \hbox{$\vec{v}\equiv (v_{4},v_{1},-v_{2})$} and \hbox{$\vec{x}\equiv (\sqrt{2}\,\mathrm{Re} X_{3},\sqrt{2}\,\mathrm{Im} X_{3},-x_{2})$} transform as $SU(2)_{R'}$-triplets (both are written in the same basis). An $SU(2)_{R'}$ rotation acts on triplets via $SO(3)$ matrices. If $\mathbf{R}\in SO(3)$, a simultaneous transformation $\vec{v}\mapsto \mathbf{R}\vec{v}$ and $\vec{x}\mapsto \mathbf{R}\vec{x}$ can change the individual matrix entries, 
    but must preserve the eigenvalues. This non-trivial feature can indeed be confirmed explicitly in Eqs.~\eqref{eq:mass-gauge-810}--\eqref{eq:mass-gauge-33b13}, providing a cross-check of their validity. 
\end{itemize}

\subsection{Vacua and scalar masses}
\label{sec:E6based331mass}

We now return to the combined potential of the scalar sector $650+78$ given by Section~\ref{sec:E6based331combined} and study its vacuum structure. We focus on cases that preserve $CL$ parity. The reason is that, in 331 models, global discrete symmetries such as \(\mathbb{Z}_2\) are often imposed by hand to constrain the Yukawa couplings and obtain a realistic pattern of fermion masses~\cite{Addazi:2022frt,Alves:2016fqe,Hernandez:2021zje}; the emergence of color-left parity as a residual discrete gauge symmetry of $E_6$ raises the question of whether some of these charge assignments could also have a gauge origin.

Moreover, the inclusion of the $650$ representation appears to be essential to achieve a vacuum preserving $CL$ parity. Indeed, as follows from the characterization of the states in~\cref{tab:singletsG331-78}, $v_{1}$ is the only $CL$-preserving $331$-singlet VEV in the $78$. It alone does not have sufficient power to break to $G_{331}$, see the gauge boson masses in \cref{tab:masses-gauge} (which imply an unbroken $SU(6)\times U(1)$). Even for multiple copies of the adjoint, the set of non-vanishing $CL$-preserving VEVs in irreps $78_I$ are $v_{1,I}$, each pointing in the same direction in its respective adjoint; their common stabilizer is the same as that of a single adjoint and thus unable to break all the way to $G_{331}$. The case $650+78$ thus turns out to be the minimal $E_6$ breaking sector for obtaining $G_{331}$ with $CL$ parity (assuming $CL$ parity as defined, i.e.~part of $E_{6}$ and thus acting trivially in the multiplicity space of each irrep).

In the following, we recover the old trinification solution of $V_{650}$ in Section~\ref{sec:E6based331svacuum} and present the new $G_{331}$ solution in Section~\ref{sec:E6based331combinedvacuum}.

\subsubsection{Trinification $s$-vacuum}
\label{sec:E6based331svacuum}

As a first step in studying the combined potential, we first recover the old trinification vacuum of $V_{650}$, for which the only non-vanishing VEV is $s$.

The sole stationarity condition in this case is
\begin{align}
    M_X^2 &= \frac{s}{36}\Bigl[
        3\sqrt{3}\,(m_1+10m_2)
        -2s\,(18\lambda_1+\lambda_2+7\lambda_3+34\lambda_4+4\lambda_5)
        \Bigr],
\end{align}
and we choose to solve it for the parameter $M_X^2$ rather than $s$. Inserting this condition into second derivatives with respect to scalar fields gives the mass matrices for this vacuum. The list of trinification representations present in the $650+78$ $E_{6}$ scalar sector is given in Table~\ref{tab:irreps-333}, where $\#$ specifies the multiplicity of each type. The mass matrices take the explicit form shown in Eqs.~\eqref{eq:mass-trinification-begin}--\eqref{eq:mass-trinification-end}, with the VEV $s$ colored \VEV{red} for visual clarity.

\begin{table}[htb]
    \centering
    \begin{tabular}{ccll}
        \toprule
            irrep & $\mathbb{R}/\mathbb{C}$ & $\#$ & $E_{6}$ origin of states \\
        \midrule
            $(8,8,1)$ & $\mathbb{R}$ & $1$ & $650$ \\
            $(8,1,8)$ & $\mathbb{R}$ & $1$ & $650$ \\
            $(1,8,8)$ & $\mathbb{R}$ & $1$ & $650$ \\
            $(8,1,1)$ & $\mathbb{R}$ & $2$ & $650,\ 78$ \\
            $(1,8,1)$ & $\mathbb{R}$ & $2$ & $650,\ 78$ \\
            $(1,1,8)$ & $\mathbb{R}$ & $2$ & $650,\ 78$ \\
            $(6,3,3)$ & $\mathbb{C}$ & $1$ & $650 $ \\
            $(3,6,\bar{3})$ & $\mathbb{C}$ & $1$ & $ 650 $ \\
            $(3,\bar{3},6)$ & $\mathbb{C}$ & $1$ & $ 650 $ \\
            $(3,\bar{3},\bar{3})$ & $\mathbb{C}$ & $3^\dagger $ & 
                $ 650,\ 650,\ 78$ \\
            $(1,1,1)$ & $\mathbb{R}$ & $2$ & $650,\ 650$ \\
        \bottomrule
    \end{tabular}
    \caption{The breakdown of the $E_{6}$ scalar sector $650+78$ into irreps of trinification $3_C\,3_L\,3_R$. For each irrep we specify whether it is real or complex ($\mathbb{R}$/$\mathbb{C}$), its multiplicity, and the $E_{6}$ origin of each copy in the same order as the basis of the mass matrices in Eqs.~\eqref{eq:mass-trinification-begin}--\eqref{eq:mass-trinification-end}. The symbol $\dagger$ indicates the presence of a would-be Goldstone mode. }
    \label{tab:irreps-333}
\end{table}

\begin{align}
    M^{2}_{(8,8,1)} &=
        \tfrac{1}{12}\,\VEV{s}\,\Bigl[-3\sqrt{3}\,m_{1}+6\sqrt{3}\,m_{2}
        +2\VEV{s}(\lambda_{2}+\lambda_{3}-8\lambda_{4}+\lambda_{5})\Bigr],
        \label{eq:mass-trinification-begin}\\
    M^{2}_{(8,1,8)} &=
        \tfrac{1}{4}\,\VEV{s}\,\Bigl[\sqrt{3}\,m_{1}+4\sqrt{3}\,m_{2}
        -\VEV{s}(8\lambda_{4}+\lambda_{5})\Bigr],
        \\
    M^{2}_{(1,8,8)} &=
        \tfrac{1}{4}\,\VEV{s}\,\Bigl[\sqrt{3}\,m_{1}+4\sqrt{3}\,m_{2}
        -\VEV{s}(8\lambda_{4}+\lambda_{5})\Bigr].
\end{align}

\begin{align}
    M^{2}_{(8,1,1)} &= \MATS{
        \frac{\VEV{s}}{12}\bigl[18\sqrt{3}\,m_{2}+\VEV{s}\bigl(\lambda_{2}-5(\lambda_{3}+4\lambda_{4}+\lambda_{5})\bigr)\bigr]
        & \frac{\VEV{s}}{48}\bigl[-4\sqrt{3}\,m'_{2}+\VEV{s}(\zeta_{1}-\zeta_{2})\bigr]
        \\[6pt]
        \frac{\VEV{s}}{48}\bigl[-4\sqrt{3}\,m'_{2}+\VEV{s}(\zeta_{1}-\zeta_{2})\bigr]
        & M^{2}_{Y}+\frac{\VEV{s}}{216}\bigl[-6\sqrt{3}\,m'_{1}+\VEV{s}(108\rho_{1}+5\rho_{2}+5\rho_{3}+2\rho_{4})\bigr]
    },
    \\
    M^{2}_{(1,8,1)} &= \MATS{
        \frac{\VEV{s}}{12}\bigl[18\sqrt{3}\,m_{2}+\VEV{s}\bigl(\lambda_{2}-5(\lambda_{3}+4\lambda_{4}+\lambda_{5})\bigr)\bigr]
        & \frac{\VEV{s}}{48}\bigl[-4\sqrt{3}\,m'_{2}+\VEV{s}(\zeta_{1}-\zeta_{2})\bigr]
        \\[6pt]
        \frac{\VEV{s}}{48}\bigl[-4\sqrt{3}\,m'_{2}+\VEV{s}(\zeta_{1}-\zeta_{2})\bigr]
        & M^{2}_{Y}+\frac{\VEV{s}}{216}\bigl[-6\sqrt{3}\,m'_{1}+\VEV{s}(108\rho_{1}+5\rho_{2}+5\rho_{3}+2\rho_{4})\bigr]
    },
    \\
    M^{2}_{(1,1,8)} &= \MATS{
        \frac{\VEV{s}}{4}\bigl[\sqrt{3}\,m_{1}-2\sqrt{3}\,m_{2}+8\VEV{s}\lambda_{4}-2\VEV{s}\lambda_{5}\bigr] & 0
        \\[6pt]
        0 & M^{2}_{Y}+\frac{\VEV{s}}{108}\bigl[6\sqrt{3}\,m'_{1}+\VEV{s}(54\rho_{1}+\rho_{2}+\rho_{3}-5\rho_{4})\bigr]
    },
\end{align}

\begin{align}
    M^{2}_{(6,3,3)} &=
        \sqrt{3}\,m_{2}\VEV{s}-\tfrac{1}{6}\,\VEV{s}^{2}\,(12\lambda_{4}+\lambda_{5}),
        \\
    M^{2}_{(3,6,\bar{3})} &=
        \sqrt{3}\,m_{2}\VEV{s}-\tfrac{1}{6}\,\VEV{s}^{2}\,(12\lambda_{4}+\lambda_{5}),
        \\
    M^{2}_{(3,\bar{3},6)} &=
        \tfrac{1}{12}\,\VEV{s}\,\Bigl(3\sqrt{3}\,m_{1}+6\sqrt{3}\,m_{2}
        -4\VEV{s}(4\lambda_{4}+\lambda_{5})\Bigr).
\end{align}

\begin{align}
    M^{2}_{(3,\bar{3},\bar{3})} &= \MATS{
        0 & 0 & 0 \\[6pt]
        0 & \frac{\VEV{s}}{18}\bigl[3\sqrt{3}\,m_{1}+30\sqrt{3}\,m_{2}-2\VEV{s}(\lambda_{3}+16\lambda_{4}+2\lambda_{5})\bigr]
        & \frac{m'_{2}\VEV{s}}{6\sqrt{6}}
        \\[6pt]
        0 & \frac{m'_{2}\VEV{s}}{6\sqrt{6}}
        & M^{2}_{Y}+\frac{\VEV{s}^{2}}{108}(54\rho_{1}+2\rho_{2}-\rho_{3}-\rho_{4})
    },
    \\
    M^{2}_{(1,1,1)} &= \MATS{
        \frac{\VEV{s}}{36}\bigl[-3\sqrt{3}\,m_{1}-30\sqrt{3}\,m_{2}+4\VEV{s}(18\lambda_{1}+\lambda_{2}+7\lambda_{3}+34\lambda_{4}+4\lambda_{5})\bigr]
        & 0
        \\[6pt]
        0 & \frac{\sqrt{3}}{4}(m_{1}+10m_{2})\VEV{s}
    }.
    \label{eq:mass-trinification-end}
\end{align}

\begin{table}[htb]
    \centering
    \small
    \setlength{\tabcolsep}{4pt}
    \renewcommand{\arraystretch}{1.15}
    \begin{tabular}{@{}l@{\hspace{1.5em}}l@{\hspace{1.5em}}l@{}}
        \textbf{Inputs:} & \textbf{Vacuum:} & \textbf{Quartic proxies:} \\[0.0ex]
        \begin{tabular}[t]{@{}lr@{\hspace{1.5em}}lr@{}}
            \toprule
                \multicolumn{2}{@{}c}{Dimensionful} & \multicolumn{2}{c@{}}{Dimensionless} \\
            \midrule
                $M_Y^2$ & $-0.0216$ & $\lambda_{1}$ & $0.00367$ \\
                $m_{1}$ & $0.0565$ & $\lambda_{2}$ & $0.0722$ \\
                $m_{2}$ & $0.0234$ & $\lambda_{3}$ & $0.0160$ \\
                $m'_{1}$ & $0.163$ & $\lambda_{4}$ & $0.0114$ \\
                $m'_{2}$ & $0.112$ & $\lambda_{5}$ & $0.0303$ \\
                $s$ & $1.00$ & $\lambda_Y$ & $0.0736$ \\
                &  & $\rho_{1}$ & $0.0715$ \\
                &  & $\rho_{2}$ & $0.287$ \\
                &  & $\rho_{3}$ & $0.826$ \\
                &  & $\rho_{4}$ & $0.341$ \\
                &  & $\zeta_{1}$ & $0.338$ \\
                &  & $\zeta_{2}$ & $0.301$ \\
                &  & $\kappa$ & $0.539$ \\
            \bottomrule
        \end{tabular}
        &
        \begin{tabular}[t]{@{}lr@{}}
            \toprule
                Parameter & Value \\
            \midrule
                $M_X^2$ & $-0.000342$ \\
            \bottomrule
        \end{tabular}
        &
        \begin{tabular}[t]{@{}lr@{}}
            \toprule
                Quantity & Value \\
            \midrule
                $\lambda'_{\text{min}}$ & $0.0674$ \\
                $\lambda'_{\text{max}}$ & $0.801$ \\
                $\lambda''_{\text{max}}$ & $18.7$ \\
            \bottomrule
        \end{tabular}
    \end{tabular}
    \par\medskip\medskip
    \textbf{Mass spectrum:} \par\smallskip
    \begin{tabular}{@{}ll@{\hspace{2em}}ll@{\hspace{2em}}ll@{}}
        \toprule
            Irrep & Masses & Irrep & Masses & Irrep & Masses \\
        \midrule
            $(8,8,1)$ & $0.0169$ & $(1,8,1)$ & $0.127,\;0.218$ & $(3,\bar{3},6)$ & $0.139$ \\
            $(8,1,8)$ & $0.186$ & $(1,1,8)$ & $0.109,\;0.156$ & $(3,\bar{3},\bar{3})$ & $0,\;0.0861,\;0.237$ \\
            $(1,8,8)$ & $0.186$ & $(6,3,3)$ & $0.112$ & $(1,1,1)$ & $0.206,\;0.355$ \\
            $(8,1,1)$ & $0.127,\;0.218$ & $(3,6,\bar{3})$ & $0.112$ &  &  \\
        \bottomrule
    \end{tabular}
    \caption{A benchmark point for the trinification vacuum. All nonzero numerical values are rounded to three significant digits, and exact zero masses are written as $0$.
    The vacuum table lists quantities determined from the stationarity conditions.
    The spectrum lists masses, not mass-squares; dimensionful quantities are expressed in the appropriate powers of $s$, with $s=1$.
    The quartic proxies satisfy Eq.~\eqref{eq:condition-boundedness-perturbativity}: $\lambda'_{\text{min}}>0$ and 
    $\lambda'_{\text{max}},\lambda''_{\text{max}}<8\pi$.
    }
    \label{tab:benchmark-333}
\end{table}

We make the following observations:
\begin{itemize}[itemsep=0cm]
    \item The labels defining the bases in \cref{tab:irreps-333} are unique up to sign (phase) redefinitions for real (complex) irreps, except for two cases. First, the two states $(1,1,1)_{650}$ are ordered by their $CL$-parity eigenvalues as $\{+1,-1\}$. Second, the orthonormal two-dimensional basis for $(3,\bar{3},\bar{3})_{650}$ is oriented in the following way: if we consider the representative $R^{1}{}_{11}$ in each copy of the irrep tensor $R^{\alpha}{}_{aa'}$, the second state of the multiplicity basis is annihilated by the $\mathrm{E}_{6}$ generator $t^{2}{}_{21}$.
    \item The mass matrix for $(3,\bar{3},\bar{3})$ contains the massless would-be Goldstone mode, as it should given that all broken generators of the symmetry breaking $E_{6}\to G_{333}$ fall into this irrep. Note that the massless mode is entirely in the irrep $650$ of $E_{6}$, cf.~Table~\ref{tab:irreps-333}.
    \item The mass matrices in general mix the scalars from the $650$ and $78$. 
        Restricting the matrices only to states in the $650$ recovers the results (up to a possible basis change) of Ref.~\cite{Babu:2023zsm} once the results therein are rotated from the $LR$ to the $CL$ parity basis. $CL$ parity shows up in our spectrum results in the form of mass relations
        \begin{align}
            M^{2}_{(8,1,8)} &=  M^{2}_{(1,8,8)}, &
            M^{2}_{(8,1,1)} &=  M^{2}_{(1,8,1)}, &
            M^{2}_{(6,3,3)} &=  M^{2}_{(3,6,\bar{3})}.
        \end{align}
    \item For a given parameter point, it is necessary to check that all scalar mass-squared matrices are positive definite (on the subspace orthogonal to the gauge-orbit directions, i.e.~excluding massless would-be Goldstone modes) to demonstrate the solution is a local minimum.
        \par
    There is in principle no guarantee that the non-tachyonicity can be achieved in all mass matrices simultaneously. To show that a viable region of parameter space with the given trinification vacuum exists, we provide a benchmark point 
    in Table~\ref{tab:benchmark-333}.
    Besides non-tachyonicity we demand two more conditions: the scalar potential must be bounded from below, and the parameter point must be perturbative, so that the tree-level analysis performed here is not qualitatively invalidated by quantum corrections. Both additional criteria are difficult to check exactly, so we use proxies: $\lambda'_{\text{min}}$
    for the minimal quartic value (in SM-singlet directions), and $\lambda'_{\text{max}},\lambda''_{\text{max}}$
    for largest eigenvalues by modulus of the scattering matrix (computed using two different submatrices), see Appendix~\ref{app:proxies} for precise definition and details. They must satisfy
    \begin{align}
        0&< \lambda'_{\text{min}}, & 
        \lambda'_{\text{max}},\lambda''_{\text{max}} & < 8\pi,
        \label{eq:condition-boundedness-perturbativity}
    \end{align}
    which is indeed the case for the benchmark point of Table~\ref{tab:benchmark-333}.
\end{itemize}

\subsubsection{A \texorpdfstring{$331$}{331} vacuum with $CL$ parity}
\label{sec:E6based331combinedvacuum}

We now turn to the main result of this work: the $331$ vacuum with $CL$ parity.

Our goal is the symmetry breaking $E_6\to G_{331}\rtimes\mathbb{Z}_2^{CL}$, obtained with five non-vanishing VEVs 
\begin{align}
    s, && x_1, && x_2, && \operatorname{Re}(X_3), && v_1, &&
\end{align}
whose characterization is provided in~\cref{tab:singletsG331-650,tab:singletsG331-78}. However, as noted at the end of~\cref{sec:E6based331warmup}, after imposing $CL$ parity, the adjoint triplet lies along the $v_1$ axis, while the $650$ triplet lies in the perpendicular plane spanned by $x_2$ and
$\sqrt{2}\operatorname{Re}(X_3)$. Rotations about the
$v_1$ axis leave the adjoint VEV fixed and can be used
to set $\operatorname{Re}(X_3)=0$. Thus, the remaining
non-vanishing VEVs can be chosen as
\begin{equation}
    s,\quad x_1,\quad x_2,\quad v_1.
\end{equation}
Alternative orientations are gauge equivalent, and their
full stabilizers are related by conjugation.

\begin{table}[hbt]
    \centering
    {\small
    \begin{tabular}{lcr@{}ll}
    \toprule
        irrep & $\mathbb{R}/\mathbb{C}$ & $\#$ & &origin of states\\
    \midrule
        $(1,1,0)$ & $\mathbb{R}$ & $10$ & ${}^{\dagger\dagger\dagger}$ & $1^{(1,0)}_{650},\,8^{(1,0)}_{650},\,8^{(3,0)}_{650},\,8^{(2,-2)}_{78},\,8^{(2,+2)}_{78},\,1^{(1,0)}_{650},\,8^{(1,0)}_{78},\,8^{(3,0)}_{78},\,8^{(2,-2)}_{650},\,8^{(2,+2)}_{650}$ \\
        $(1,1,+1)$ & $\mathbb{C}$ & $4$ & ${}^{\dagger\dagger}$ & $8^{(2,+1)}_{650},\,8^{(3,-1)}_{78},\,8^{(2,+1)}_{78},\,8^{(3,-1)}_{650}$ \\
        $(1,8,0)$ & $\mathbb{R}$ & $6$ && $8^{(2,+2)}_{650},\,1^{(1,0)}_{650},\,8^{(1,0)}_{650},\,8^{(3,0)}_{650},\,1^{(1,0)}_{78},\,8^{(2,-2)}_{650}$ \\
        $(1,8,+1)$ & $\mathbb{C}$ & $2$ && $8^{(2,+1)}_{650},\,8^{(3,-1)}_{650}$ \\
        $(3,\bar{3},-\frac{2}{3})$ &$\mathbb{C}$ & $6$ & ${}^{\dagger}$ & $6^{(3,+2)}_{650},\,\bar{3}^{(2,0)}_{650},\,\bar{3}^{(2,0)}_{650},\,6^{(2,0)}_{650},\,\bar{3}^{(2,0)}_{78},\,6^{(1,-2)}_{650}$ \\
        $(3,\bar{3},+\frac{1}{3})$ & $\mathbb{C}$ & $8$ & ${}^{\dagger\dagger}$ & $\bar{3}^{(1,+1)}_{650},\,\bar{3}^{(1,+1)}_{650},\,6^{(3,+1)}_{650},\,\bar{3}^{(1,+1)}_{78},\,\bar{3}^{(2,-1)}_{650},\,\bar{3}^{(2,-1)}_{650},\,6^{(2,-1)}_{650},\,\bar{3}^{(2,-1)}_{78}$ \\
        $(3,\bar{3},+\frac{4}{3})$ & $\mathbb{C}$ & $1$ && $6^{(3,0)}_{650}$ \\
        $(3,6,-\frac{2}{3})$ & $\mathbb{C}$ & $1$ && $\bar{3}^{(2,0)}_{650}$ \\
        $(3,6,+\frac{1}{3})$ & $\mathbb{C}$ & $2$ && $\bar{3}^{(1,+1)}_{650},\,\bar{3}^{(2,-1)}_{650}$ \\
        $(8,1,0)$ & $\mathbb{R}$ & $6$ && $8^{(2,+2)}_{650},\,1^{(1,0)}_{650},\,8^{(1,0)}_{650},\,8^{(3,0)}_{650},\,1^{(1,0)}_{78},\,8^{(2,-2)}_{650}$ \\
        $(8,1,+1)$ & $\mathbb{C}$ & $2$ && $8^{(2,+1)}_{650},\,8^{(3,-1)}_{650}$ \\
        $(8,8,0)$ & $\mathbb{R}$ & $1$ && $1^{(1,0)}_{650}$ \\
        $(6,3,-\frac{1}{3})$ & $\mathbb{C}$ & $2$ && $3^{(1,-1)}_{650},\,3^{(2,+1)}_{650}$ \\
        $(6,3,+\frac{2}{3})$ & $\mathbb{C}$ & $1$ && $3^{(2,0)}_{650}$ \\
    \bottomrule
    \end{tabular}
    }
    \caption{The decomposition of $E_{6}$ scalars in the representations $650+78$ into $G_{331}$ representations. We specify for each whether it is real/complex ($\mathbb{R}$/$\mathbb{C}$), its multiplicity $\#$, and the explicit list of all copies (in the same order used for mass matrices given in Appendix~\ref{app:331-results-masses}). Each $\dagger$ following the multiplicity indicates a massless would-be Goldstone mode arising from the $(3,\bar{3},\bar{3})$ or $(1,1,8)$ trinification irreps, see main text. The individual states are labeled using the format $\mathbf{R}_{\mathbf{E}}^{(\mathbf{r},2R')}$, where $\mathbf{R}$ is the $SU(3)_R$ irrep of its origin, $\mathbf{r}$ the $SU(2)_R$-irrep of its origin, $\mathbf{E}$ the $E_{6}$-irrep of its origin, and $R'$ the charge under $t_{R'}$ in $SU(2)_{R'}$. The specifications determine the basis almost uniquely up to sign/phase conventions, see main text. 
    }
    \label{tab:331-irreps}
\end{table}

Given the full potential in~\cref{eq:fullpotential}, we solve the four independent stationarity conditions for the parameters $M_X^2$, $M_Y^2$, $\rho_2$ and $m_1'$. The solution is then inserted into second derivatives of the potential to obtain mass matrices for all the $331$-irreps inside the $650+78$. Although this is the main technical result of this section, the explicit expressions have been relegated to \cref{app:331-results} due to their prohibitive length and complexity.  

\begin{table}[!t]
    \centering
    \small
    \setlength{\tabcolsep}{4pt}
    \renewcommand{\arraystretch}{1.15}
    \begin{tabular}{@{}l@{\hspace{1.5em}}l@{\hspace{1.5em}}l@{}}
        \textbf{Inputs:} & \textbf{Vacuum:} & \textbf{Quartic proxies:} \\[0.0ex]
        \begin{tabular}[t]{@{}lr@{\hspace{1.5em}}lr@{}}
            \toprule
                \multicolumn{2}{@{}c}{Dimensionful} & \multicolumn{2}{c@{}}{Dimensionless} \\
            \midrule
                $m_{1}$ & $0.0385$ & $\lambda_{1}$ & $0.00479$ \\
                $m_{2}$ & $0.0700$ & $\lambda_{2}$ & $0.0594$ \\
                $m'_{2}$ & $0.270$ & $\lambda_{3}$ & $0.0224$ \\
                $s$ & $1.00$ & $\lambda_{4}$ & $0.00912$ \\
                $v_1$ & $3.71$ & $\lambda_{5}$ & $0.0485$ \\
                $x_1$ & $2.17$ & $\lambda_Y$ & $0.101$ \\
                $x_2$ & $1.93$ & $\rho_{1}$ & $0.0353$ \\
                &  & $\rho_{3}$ & $0.748$ \\
                &  & $\rho_{4}$ & $0.369$ \\
                &  & $\zeta_{1}$ & $0.538$ \\
                &  & $\zeta_{2}$ & $0.193$ \\
                &  & $\kappa$ & $0.491$ \\
            \bottomrule
        \end{tabular}
        &
        \begin{tabular}[t]{@{}lr@{}}
            \toprule
                Parameter & Value \\
            \midrule
                $M_X^2$ & $-0.269$ \\
                $M_Y^2$ & $-1.49$ \\
                $m'_{1}$ & $0.457$ \\
                $\rho_{2}$ & $1.12$ \\
            \bottomrule
        \end{tabular}
        &
        \begin{tabular}[t]{@{}lr@{}}
            \toprule
                Quantity & Value \\
            \midrule
                $\lambda'_{\text{min}}$ & $0.0771$ \\
                $\lambda'_{\text{max}}$ & $0.961$ \\
                $\lambda''_{\text{max}}$ & $20.0$ \\
            \bottomrule
        \end{tabular}
    \end{tabular}
    \par\medskip\medskip
    \textbf{Mass spectrum:}\par\smallskip
    {\footnotesize
    \begin{tabular}{@{}ll@{\hspace{1.5em}}ll@{}}
        \toprule
            Irrep & Masses & Irrep & Masses \\
        \midrule
            $(1,1,0)$ & $0,\;0,\;0,\;0.305,\;0.473,\;0.568,\;0.858,\;0.965,\;1.18,\;1.69$ & $(1,8,+1)$ & $0.416,\;0.832$ \\
            \addlinespace[0.5ex]
            $(1,1,+1)$ & $0,\;0,\;0.618,\;0.661$ & $(8,1,+1)$ & $0.416,\;0.832$ \\
            \addlinespace[0.5ex]
            $(1,8,0)$ & $0.299,\;0.468,\;0.524,\;0.782,\;0.990,\;1.08$ & $(3,6,-\tfrac{2}{3})$ & $0.576$ \\
            \addlinespace[0.5ex]
            $(8,1,0)$ & $0.299,\;0.468,\;0.524,\;0.782,\;0.990,\;1.08$ & $(6,3,+\tfrac{2}{3})$ & $0.576$ \\
            \addlinespace[0.5ex]
            $(3,\bar{3},-\tfrac{2}{3})$ & $0,\;0.254,\;0.409,\;0.464,\;0.926,\;1.05$ &      $(3,6,+\tfrac{1}{3})$ & $0.655,\;0.707$ \\
            \addlinespace[0.5ex]
            $(3,\bar{3},+\tfrac{1}{3})$ & $0,\;0,\;0.479,\;0.486,\;0.646,\;0.790,\;0.824,\;0.980$ & $(6,3,-\tfrac{1}{3})$ & $0.655,\;0.707$ \\
            \addlinespace[0.5ex]
            $(3,\bar{3},+\tfrac{4}{3})$ & $0.502$ & $(8,8,0)$ & $0.404$ \\
        \bottomrule
    \end{tabular}
    }
    \caption{A benchmark point for the $331$ vacuum. All nonzero numerical values are rounded to three significant digits, and exact
    zero masses are written as $0$. The vacuum tabular lists quantities determined from the stationarity conditions. 
    The spectrum lists masses, not mass-squares; dimensionful quantities are
    expressed in the appropriate powers of $s$, with $s=1$.
    The quartic proxies satisfy Eq.~\eqref{eq:condition-boundedness-perturbativity}.}
        \label{tab:benchmark-331}
\end{table}

We conclude with a detailed discussion of the results:
\begin{itemize}[itemsep=0.0cm]
    \item \textbf{Irreps.} 
        Moving from $G_{333}$ to $G_{331}$, the factor $SU(3)_R$ is broken to $U(1)_X$, which is reflected by $331$-irrep labels 
    specifying the $U(1)_X$ charge in their third entry. \Cref{tab:331-irreps} lists the $G_{331}$ irreps appearing in the spectrum, whether they are real or complex, their multiplicity and the $G_{333}$ states they originate from.
    $G_{331}$ irreps of the same type can mix, regardless of their $G_{333}$ and $E_{6}$ origin, seen explicitly by off-diagonal entries in the mass matrices of Eqs.~\eqref{eq:masses-331-begin}--\eqref{eq:masses-331-end}.
    \par
    The origin labels in \cref{tab:331-irreps} uniquely determine (up to sign/phase conventions for real/complex fields) the basis for each multiplicity space of $331$-irreps, except for a few cases.
    For the sake of completeness and reproducibility, we now address the remaining ambiguities. For $(1,1,0)$, the order of the two $1_{650}^{(1,0)}$ states is given by their eigenvalues under $CL$ parity being $\{+1,-1\}$. In $(3,\bar{3},-\tfrac{2}{3})$, the orthonormal two-dimensional basis of states with label $\bar{3}_{650}^{(2,0)}$ is characterized by the first state being annihilated by the $E_{6}$ generator $t^{1}{}_{22}$ assuming the representative $R^{1}{}_{1}$ in the irrep tensor $R^{\alpha}{}_{a}$ is engaged. Finally, in $(3,\bar{3},+\tfrac{1}{3})$, the orthogonal bases for the two duplicate pairs with labels $\bar{3}_{650}^{(1,+1)}$ and $\bar{3}_{650}^{(2,-1)}$ are characterized by the first state of the basis being annihilated by the generators $t^{1}{}_{23}$ and $t^{1}{}_{21}$, respectively, when $R^{1}{}_{1}$ components of irrep tensors $R^{\alpha}{}_{a}$ are engaged.
    \item \textbf{Goldstones.}
        The unbroken group $G_{331}$ has $8+8+1=17$ generators, so $78-17=61$ generators of $E_6$ are broken and the scalar spectrum must contain $61$ real would-be Goldstone modes. Of these, $54$ are from the complex $(3,\bar{3},\bar{3})$ generators that already break in the trinification vacuum and an additional $7$ from $SU(3)_R\to U(1)_X$ breaking.  
        Their location in the $331$-irrep breakdown is indicated by $\dagger$ symbols in \Cref{tab:331-irreps}, corresponding to $G_{333}\to G_{331}$ branching rules
        \begin{align}
            (1,1,8) &\to (1,1,0)_X \;\oplus\; 3\times (1,1,0) \;\oplus\; 2\times (1,1,+1) \;\oplus\; 2\times (1,1,-1), 
                \label{eq:branching-333-to-331-1}\\
            (3,\bar{3},\bar{3}) &\to (3,\bar{3},-\tfrac{2}{3}) \;\oplus\; 2\times (3,\bar{3},+\tfrac{1}{3}),
                \label{eq:branching-333-to-331-2}
        \end{align}
        whereby $(1,1,0)_X$ is the only unbroken generator on the right-hand sides of Eqs.~\eqref{eq:branching-333-to-331-1} and \eqref{eq:branching-333-to-331-2}, and complex irreps $(1,1,+1)$ and $(1,1,-1)$ have their states related by conjugation. The three broken singlets $(1,1,0)$ span the Lie algebra of $SU(2)_{R'}$.       
        The would-be Goldstone pattern we described is indeed found in the mass matrices of Eqs.~\eqref{eq:masses-331-begin}--\eqref{eq:masses-331-end}, serving as a non-trivial cross-check of the expressions.
    \item \textbf{Benchmark point.} As we did in the trinification vacuum, we provide a benchmark point in Table~\ref{tab:benchmark-331} to demonstrate the existence of a region in parameter space where the 331 solution is a local minimum. We provide the numeric values for input parameters, quantities computed from stationarity conditions, and the scalar spectrum. The latter clearly demonstrates the stated pattern of zero-mass would-be Goldstone modes and $CL$ parity. The dimensionful parameters have been normalized to units of $s$, i.e.~such that $s=1$, and $M_{X}^{2},M^{2}_{Y}<0$ so that the $  E_{6}$-preserving vacuum is destabilized. The viability criteria the point fulfills are the following. First, the scalar spectrum is non-tachyonic, with massless modes only in would-be Goldstone directions, demonstrating that the stationary solution is a local minimum rather than a saddle point or maximum. Second, the quartic conditions for $\lambda'_{\text{min}},\lambda'_{\text{max}},\lambda''_{\text{max}}$ of Eq.~\eqref{eq:condition-boundedness-perturbativity} are fulfilled; these are proxies for the potential to be bounded from below and the parameter point being consistent with perturbativity constraints, see Appendix~\ref{app:proxies}.
\end{itemize}

\FloatBarrier
\section{Summary and conclusions}
\label{sec:summary}
In this work, we have initiated a systematic investigation of the $331$ scenario emerging from an $E_6$ gauge symmetry. Rather than considering the more commonly studied breaking patterns proceeding through $SU(6)$, we have explored the possibility that the gauge group $G_{331}\equiv SU(3)_C\times SU(3)_L\times U(1)_X$ may emerge directly from $E_6$ through suitable vacuum configurations of the $650$ and $78$ representations. 

A central part of our analysis has focused on identifying the vacuum configurations capable of connecting the $E_6$ theory to the $331$ gauge structure. By studying the Standard Model singlet directions within the $650$ and $78$ representations, together with the corresponding combined scalar potential, we have identified a suitable combination of VEVs leading to the desired symmetry breaking pattern, $E_6\rightarrow G_{331}\rtimes\mathbb{Z}_2^{CL}$.
In particular, the resulting vacuum preserves the residual $\mathbb{Z}_2^{CL}$ symmetry, which constitutes a distinctive feature of this construction.

Furthermore, we argued the scalars $650+78$ actually represents the minimal $E_{6}$ symmetry-breaking sector capable of leading to a $331$ scenario with preserved $CL$ parity. The $78$ and $650$ are the only non-trivial $E_{6}$ representations below dimension $1000$ that contain $G_{331}$-singlets. Neither of them  can break $E_{6}$ down to $331$ on its own, and the $650$ is necessary if $CL$ parity is to be preserved.

The present analysis provides a starting point for a more comprehensive investigation of the phenomenological and theoretical implications of this scenario, along the lines of~\cite{Babu:2023zsm,Babu:2024ecl}. Among the natural directions for further study are the construction of a realistic fermion sector and the investigation of the resulting Yukawa structure. The phenomenological consequences of the residual $\mathbb{Z}_2^{CL}$ symmetry also deserve further investigation.

\section*{Acknowledgements}
M.C. would like to thank the Università degli Studi di Napoli ``Federico II'' for the hospitality provided during this collaboration. G.R. acknowledges
support from INFN project EPICA.

\appendix
\section{Basics of the \texorpdfstring{$331$}{331} models}
\label{app:basic331}
One of the simplest gauge extensions of the Standard Model (SM) is obtained by promoting the electroweak group from $SU(2)_L\times U(1)_Y$ to $SU(3)_L\times U(1)_X$~\cite{Singer:1980sw,Pisano:1992bxx,Frampton:1992wt,Sanchez:2001ua,Ponce:2001jn,Diaz:2003dk,Buras:2012dp,Deppisch:2016jzl,Popov:2022yeh,Morisi:2025svd,Bian:2026tco,Doff:2026kcs,Addazi:2016xuh}. This enlargement has been previously considered in e.g.~\cite{YNDURAIN1976195,FRITZSCH197699} and originally this setup has been explored in order to address the problematic high-energy behavior of some electroweak processes.\\
The enlarged gauge group introduces five additional gauge bosons associated with the extra generators of $SU(3)_L$, as well as new fermionic states. The electric charge operator is given by~\cite{Buras:2012dp}:
\begin{equation}
Q=t_3+\beta\,t_8+X\,\mathbf{1}\,,
\end{equation}
where $X$ is the quantum number associated with $U(1)_X$ and the new parameter $\beta$ parametrizes the freedom in embedding the electromagnetic $U(1)_Q$ into the three diagonal generators of $SU(3)_L\times U(1)_X$. \\
A crucial requirement for any gauge theory is the absence of gauge anomalies~\cite{Weinberg:1995mt,Weinberg:1996kr,Schwartz:2014sze}. For the $SU(3)$ gauge group, the cubic gauge anomaly is characterized
by the following coefficient:
\begin{equation}
    A(R)\equiv \frac{\mathrm{Tr}\left(t^A_R\{t^B_R,t^C_R\} \right)}
    {\mathrm{Tr}\left(t^A_F\{t^B_F,t^C_F\} \right)}\,,
\end{equation}
where $R$ stands for the representation of the considered spinor $\psi_i$ and $F$ stands for the fundamental representation.\footnote{
Recall that for conjugate representations, $A(R^*)=-A(R)$; hence, any self-conjugate representation satisfies $A(R)=0$. Self-conjugate representations can be real or pseudoreal. While real representations allow a Majorana mass term for a
single Weyl fermion, pseudoreal representations require at least two Weyl multiplets to construct a non-vanishing mass term.
} 

Taking into account the anomaly cancellation conditions in $331$ models, together with the requirement of integer electric charges for the gauge bosons and the reality of the gauge couplings, one finds that the allowed values of the additional parameter are $\beta=\pm \frac{1}{\sqrt{3}}\, , \, \pm \sqrt{3}$ and that the number of quarks, denoted as $n_{quarks}$, has to be equal to $n_{quarks}=3N_F$, with $N_F\leq 5$~\cite{Calabrese:2023ryr}.\footnote{The upper bound on $N_F$ follows from requiring QCD to remain asymptotically free, which limits the number of quark flavours to $n_{\mathrm{quarks}}\leq 16$. Since each family contributes three quark flavours, this implies $N_F\leq 5$.} It is important to notice that $N_F$ is not necessarily a multiple of the colour number, as suggested in the literature.\footnote{
The bound $N_F\leq 5$ relies on asymptotic freedom of $SU(3)_C$
when all $3N_F$ quark flavours are active.
We denote by $n_f$ the number of quark flavours active in QCD at the
energy scale $\mu$, which can be smaller than
$n_{\mathrm{quarks}}$ when some exotic quarks decouple.
The conformal-window question for $n_f=12$ or $15$ concerns the massless many-flavour
$SU(3)$ gauge theory. In particular, Ref.~\cite{PhysRevD.86.054506}
investigates the $n_f=12$ theory, while
Ref.~\cite{PhysRevD.111.034516} studies $2\leq n_f\leq 8$
and estimates the lower edge of the conformal window by
extrapolation. In a $331$ model, however, quarks beyond the SM
ones may be sufficiently heavy to decouple at their respective
mass thresholds. Thus, below these thresholds, the effective
$SU(3)_C$ theory contains only the quarks that remain light
at the scale considered.
}

For $|\beta|=\frac{1}{\sqrt{3}}$, the Beyond Standard Model (BSM) quarks carry the same electric charges as the SM quarks, namely $-1/3$ and $2/3$~\cite{Buras:2012dp}. In contrast, for $|\beta|=\sqrt{3}$, the additional quarks are genuinely exotic, carrying non-SM electric charges. This realization also features the so-called bilepton gauge bosons $Y^{\pm\pm}$, which do not couple at tree level to pairs of SM quarks and can decay into same-sign pairs of SM leptons.\\
Concerning the spontaneous symmetry breaking of the 331 gauge model, we have to consider the presence of scalar fields. Since scalar fields are also responsible for the Yukawa interactions, a natural choice could be the fundamental representation. Indeed, given a vector (fundamental) representation of $SU(N)$, the minimization procedure of the scalar potential gives rise to $2N-1$ massive and $(N-1)^2-1$ massless gauge bosons, breaking the symmetry to $SU(N-1)$~\cite{Li:1973mq}. The corresponding symmetry breaking chain is then:
\begin{equation}
    SU(3)_L\times U(1)_X\xrightarrow{\mu_{331}}SU(2)_L\times U(1)_Y\xrightarrow{\mu_{EW}}U(1)_Q\,,
\end{equation}
where $\mu_{331}$ is an intermediate scale and $\mu_{EW}$ is the electroweak scale. A detailed analysis of the scalar potential can be found in~\cite{Diaz:2003dk}, while further developments concerning the Landau-pole problem in the minimal 331 model are discussed in~\cite{Morisi:2025svd}.

\section{Some features of the Weyl group}
\label{app:Weylgroup}
Let $G$ be a compact connected Lie group and $T$ a torus, i.e.~a Lie group isomorphic to $\mathbb{R}^k/\mathbb{Z}^k$ for some $k$. A subgroup $T\subset G$ is called a maximal torus if there is no other torus $T'$ with $T\subset T'\subset G$. It turns out $G$ always contains a maximal torus $T$, which is unique up to conjugation and can be viewed as a maximal connected abelian subgroup~\cite{Brocker:1995}. Moreover, let $N$ be the normalizer of $T$ in $G$ i.e. $N=\{g\in G\,|\,gTg^{-1}=T\}$, then $W=N/T$ is called the Weyl group of $G$. According to this relation, the Weyl group depends upon the choice of a maximal torus $T$. However, one can show that all maximal tori are conjugate, so different choices of $T$ yield isomorphic Weyl groups. The Weyl group acts effectively on the maximal torus, i.e.~the homomorphism $W\rightarrow \mathrm{Aut}
(T)$ defined by the action of $W$ on $T$ is injective, thus $W$ can be seen as a group of automorphisms of $T$. Two elements of the maximal torus are conjugate in $G$ if and only if they lie in the same orbit under the action of the Weyl group.\\
One can also define the Weyl group in a different fashion~\cite{Knapp:2002}. Let $T$ be the maximal torus and $t_0$ its Lie algebra. The complexification of Lie algebras will be indicated by dropping subscripts 0. Let $\Delta(g,t)$ be the set of roots of the complexified Lie algebra $g$, of the compact connected Lie group $G$, with respect to $t$. The center $Z_{g_0}$ of $g_0$ is contained in $t_0$, and all roots vanish on its complexification $Z_g$. The roots on $t_0$ are purely imaginary and we define $t_{\mathbb{R}}=it_0$ the real form of $t$ on which all the roots are real. For $\alpha\in \Delta(g,t)$, the root reflection $s_\alpha$ is given by
\begin{equation}
    s_\alpha(\lambda)=\lambda-\frac{2\braket{\lambda,\alpha}}{|\alpha|^2}\alpha\,,
\end{equation}
where $\lambda\in t_{\mathbb{R}}^*$, where the $*$ stands for the dual space. The Weyl group $W(\Delta(g,t))$ is the group generated by the $s_\alpha$'s. For a compact connected Lie group $G$ with maximal torus $T$, one can prove that the analytically defined Weyl group $W(G,T)$, when considered as acting on $t^*_{\mathbb{R}}$, coincides with the algebraically defined Weyl group $W(\Delta(g,t))$.\\
As an example, consider the case of $SU(2)$. The maximal torus
$T$ is given by the diagonal matrices, and a representative
of the non-trivial Weyl element in its normalizer is
\begin{equation}
    n_\alpha=
    \begin{pmatrix}
        0&1\\
        -1&0
    \end{pmatrix}
    \in N(T).
\end{equation}
Let $H=\operatorname{diag}(1,-1)$ denote the Cartan generator.
The conjugation action of $n_\alpha$ on $H$ is
\begin{equation}
    n_\alpha H n_\alpha^{-1}=-H\,,
\end{equation}
thus realizing the Weyl reflection. Moreover, $n_\alpha$
satisfies $n_\alpha^2=-\mathbb{1}\in T$. Therefore, its
equivalence class $s_\alpha=n_\alpha T\in N(T)/T$ has
order two. Let the bar symbol denote conjugation of $\mathfrak{sl}(2,\mathbb{C})$
with respect to $\mathfrak{su}(2)$. We then have
\begin{equation}
    E_\alpha=
    \begin{pmatrix}
        0&1\\
        0&0
    \end{pmatrix},
    \qquad
    \overline{E_\alpha}=
    \begin{pmatrix}
        0&0\\
        -1&0
    \end{pmatrix},
\end{equation}
so that the representative of the Weyl reflection can be
written as
\begin{equation}
    n_\alpha=
    e^{\frac{\pi}{2}(E_\alpha+\overline{E_\alpha})}.
\end{equation}
Finally, one can show that the Weyl group of $SU(N)$ is the symmetric group $S_N$ and the case $N=3$ is explicitly studied in~\cite{Georgi:1999wka}.

\section{Boundedness from below and perturbativity}
\label{app:proxies}

For a parameter point to describe a physically viable vacuum, the scalar potential must be bounded from below and the calculation should be amenable to perturbative methods, so that the tree-level analyses undertaken in Sections~\ref{sec:E6based331svacuum} and \ref{sec:E6based331combinedvacuum} are robust under quantum corrections. We describe below what criteria we use as proxies for these properties.

Suppose the quartic scalar terms in the Lagrangian take the form
\begin{align}
    \mathcal{L} \supset -\tfrac{1}{4!}\,\lambda_{ijkl}\,\phi^i \phi^j \phi^k \phi^l,
\end{align}
where $\phi^i$ is a list of all real scalar fields (canonically normalized) and $\lambda_{ijkl}$ is a completely symmetric tensor of rank $4$; it can be extracted by
\begin{align}
    \lambda_{ijkl} &= \frac{\partial^4 V}{\partial\phi^i\,\partial\phi^j\,\partial\phi^k\,\partial\phi^l}.
\end{align}

\subsection{Boundedness}

The behavior of the scalar potential at large field values will be determined by the quartic coefficients. Let $n^i$ be a unit direction in field space, i.e.~$\delta_{ij}n^i n^j=1$. For a 1D scalar potential restricted to that direction, the quartic coefficient takes the form
\begin{align}
    \lambda(n^{i})&:= \lambda_{ijkl}\, n^i n^j n^k n^l. \label{eq:boundedness1}
\end{align}
The potential is bounded from below if $\lambda(n^i) >0$ for all directions $n^i$. Conversely, finding a direction $n^{i}$ for which $\lambda(n^i)< 0$ shows the potential is not bounded from below, and for directions where $\lambda(n^i)=0$ the behavior of the potential is determined by parameters of cubic or quadratic invariants. In practice we can check the inequality $\lambda(n^i) >0$ holds by numerically minimizing the quartic with respect to all directions:
\begin{align}
    \lambda_{\text{min}} := \min_{n^{i}\in S^{N-1}} \lambda(n_{i}), \label{eq:boundedness2}
\end{align}
where $N$ is the range of the index $i$, i.e.~the number of real scalar fields. Obtaining $\lambda_{\text{min}}>0$ gives a sufficient condition for the potential to be bounded from below. 

Since the number of real fields in our model $N=650+78$ is prohibitively large, we limit the calculation in Eqs.~\eqref{eq:boundedness1} and \eqref{eq:boundedness2} to the $16$ SM-singlet directions listed in Eqs.~\eqref{eq:VEV-definitions-650} and \eqref{eq:VEV-definitions-78} (adding the SM-singlet $t^{8}_L/\sqrt{6}$ to the latter). A given parameter point gives $16^4$ explicit values $\lambda_{ijkl}$ in this SM-singlet subspace, from which the approximation for $\lambda_{\text{min}}$ is computed by minimizing with a differential evolution algorithm. We ran the minimization until the spread of values in a generation of size $160$ ($10$ points per dimension) is smaller in absolute terms than $10^{-5}$, where the procedure is repeated multiple times to demonstrate the robustness of the minimized result. We label this proxy as $\lambda'_{\text{min}}$ and will demand from a parameter point that $\lambda'_{\text{min}}>0$: this will serve as numerical evidence that $\lambda_{\text{min}}>0$.

\subsection{Perturbativity}

In our benchmark points, we take dimensionful couplings corresponding to similar mass scales, so the most important parameters for perturbativity are the dimensionless quartics.

A naive criterion could be that all original quartic parameters are smaller than $1$ in size. This, however, neglects possible coefficients multiplying quadruplets of canonically normalized fields arising from the computation of invariants.
Clearly a more concise and systematic criterion is necessary. 

We make use of the concept of perturbative unitarity and the condition that the zero-th partial wave $a_{0}$ in any two-to-two scattering must satisfy
\begin{align}
    |\mathrm{Re}\,a_{0}| \leq \tfrac{1}{2}.
    \label{eq:perturbative-unitarity-1}
\end{align}
Following \cite{Goodsell:2018tti}, in the large momentum limit $s\to \infty$ (for Mandelstam variable $s$) of $ij\to kl$ scattering, the $J=0$ partial wave can be written as
\begin{align}
    (a_{0})_{(ij)(kl)} &= -\frac{\lambda_{ijkl}}{16\pi \sqrt{2^{\delta_{ij}+\delta_{kl}}}}.
    \label{eq:perturbative-unitarity-2}
\end{align}
This expression gives matrix entries of all possible $ij\to kl$ scattering processes, where the basis consists of unordered state pairs $(ij)$ and $(kl)$, i.e.~the pair basis runs over $i\geq j$ and $k\geq l$. All eigenvalues of such a matrix $a_{0}$, including its largest, must satisfy Eq.~\eqref{eq:perturbative-unitarity-1}. We define $\lambda_{\text{max}}$ as the largest modulus of eigenvalues of the matrix $\tilde{\lambda}_{(ij)(kl)}$ in the unordered basis:
\begin{align}
    \lambda_{\text{max}}:= \max \Bigl| \mathrm{eig} \bigl[\tilde{\lambda}_{(ij)(kl)}\bigr]\Bigr|,
    \label{eq:lambdamax-exp}
\end{align}
where 
\begin{align}
    \tilde{\lambda}_{(ij)(kl)} := \tfrac{\lambda_{ijkl}}{ \sqrt{2^{\delta_{ij}+\delta_{kl}}}}.
\end{align}
Comparing with Eqs.~\eqref{eq:perturbative-unitarity-1} and \eqref{eq:perturbative-unitarity-2}, perturbative unitarity requires $\lambda_{\text{max}}< 8\pi$.

As was the case for the criterion of boundedness, the large number of real scalars makes the full calculation prohibitively expensive: the full scalar scattering matrix has size $\binom{650+78+1}{2}$. We instead compute two proxy quantities for a given parameter point:
\begin{enumerate}[itemsep=0cm]
    \item 
        We define $\lambda'_{\text{max}}$ as the quantity computed using Eq.~\eqref{eq:lambdamax-exp}, where quartic couplings $\tilde{\lambda}_{(ij)(kl)}$ are restricted to the $16$-dimensional SM-singlet subspace, yielding a matrix of size $\binom{16+1}{2}$.
    \item 
        In perturbative unitarity considerations, the largest scattering is often achieved in singlet scattering channels. Suppose $x_{a}$ denotes a canonically-normalized orthogonal real basis of states for the irrep $650$, and $y_b$ denotes an analogous basis for the $78$. The singlet scattering channels are then defined as
        \begin{align}
            |S_{X}\rangle &:= \frac{1}{\sqrt{650}} 
                \sum_{a=1}^{650} \tfrac{1}{\sqrt{2}} \,|x_a x_a \rangle, &
            |S_{Y}\rangle &:= \frac{1}{\sqrt{78}} 
                \sum_{b=1}^{78} \tfrac{1}{\sqrt{2}} \,|y_b y_b \rangle.
            \label{eq:singlet-scattering-channels}
        \end{align}
        We define $\lambda''_{\text{max}}$ to be computed from
        Eq.~\eqref{eq:lambdamax-exp} by restricting the scattering matrix to the basis of Eq.~\eqref{eq:singlet-scattering-channels}:
        \begin{align}
            \tilde{\lambda}_{IJ} &= \frac{1}{2\sqrt{\mathrm{dim}\, I}\sqrt{\mathrm{dim}\, J}}
            \sum_{a\in I}\sum_{b\in J} \lambda_{aabb},
        \end{align}
        where $I,J\in \{X,Y\}=\{650,78\}$ and the $\lambda_{aabb}$ coefficients are computed in the aforementioned orthonormal bases. Explicit computation gives
        \begin{align}
            \tilde{\lambda}_{IJ} &=\MATS{
                652 \lambda_{1}+\frac{434}{9}\lambda_{2}+\frac{2264}{9}\lambda_{3}+\frac{1868}{9}\lambda_{4}+\frac{260}{9}\lambda_{5} & 65 \sqrt{3} \rho_{1}+\frac{65}{9 \sqrt{3}}\rho_{2}-\frac{5}{18 \sqrt{3}}\rho_{3}-\frac{65}{18 \sqrt{3}}\rho_{4} \\
                65 \sqrt{3} \rho_{1}+\frac{65}{9 \sqrt{3}}\rho_{2}-\frac{5}{18 \sqrt{3}}\rho_{3}-\frac{65}{18 \sqrt{3}}\rho_{4} & 80 \lambda_{Y} \\
            },
        \end{align}
        and $\lambda''_{\text{max}}$ is then its largest eigenvalue (by modulus).
\end{enumerate}
We shall demand from our parameter point that $\lambda'_{\text{max}},\lambda''_{\text{max}}<8\pi$. Note that these constitute necessary conditions for the full high-energy unitarity test in scalar quartic-contact couplings, with gauge interactions neglected and 
no assessment of constraints involving dimensionful couplings. Nevertheless, the criteria establish at least some non-trivial perturbative restrictions on the quartics.

\section{The 331 solution explicitly}
\label{app:331-results}

\newcommand{\VEVV}[2]{\textcolor{red}{#1}_{\textcolor{red}{#2}}}
\newcommand{\COMPcolor}[1]{\textcolor{blue}{#1}}
\newcommand{\COMPs}{\VEVV{\tilde{s}}{}}
\newcommand{\COMPxone}{\VEVV{\tilde{x}}{1}}
\newcommand{\COMPxtwo}{\VEVV{\tilde{x}}{2}}
\newcommand{\COMPlone}{L_{1}}
\newcommand{\COMPltwo}{L_{2}}
\newcommand{\COMPlthree}{L_{3}}
\newcommand{\COMProne}{R}
\newcommand{\COMPzone}{Z}
\newcommand{\COMPN}{\mathcal{N}}
\newcommand{\COMPaone}{\COMPcolor{a}_{\COMPcolor{1}}}
\newcommand{\COMPbone}{\COMPcolor{b}_{\COMPcolor{1}}}
\newcommand{\COMPbtwo}[2]{\COMPcolor{b}_{\COMPcolor{2}}^{[#1,#2]}}
\newcommand{\COMPbthree}{\COMPcolor{b}_{\COMPcolor{3}}}
\newcommand{\COMPbfour}{\COMPcolor{b}_{\COMPcolor{4}}}
\newcommand{\COMPcone}{\COMPcolor{c}_{\COMPcolor{1}}}
\newcommand{\COMPctwo}{\COMPcolor{c}_{\COMPcolor{2}}}
\newcommand{\COMPBone}[1]{\COMPcolor{B}_{\COMPcolor{1}}^{[#1]}}
\newcommand{\COMPBtwo}[1]{\COMPcolor{B}_{\COMPcolor{2}}^{[#1]}}
\newcommand{\COMPBthree}[1]{\COMPcolor{B}_{\COMPcolor{3}}^{[#1]}}
\newcommand{\COMPBfour}[2]{\COMPcolor{B}_{\COMPcolor{4}}^{[#1,#2]}}
\newcommand{\COMPBfive}{\COMPcolor{B}_{\COMPcolor{5}}}
\newcommand{\COMPBsix}[1]{\COMPcolor{B}_{\COMPcolor{6}}^{[#1]}}
\newcommand{\COMPBseven}[1]{\COMPcolor{B}_{\COMPcolor{7}}^{[#1]}}
\newcommand{\COMPCone}[2]{\COMPcolor{C}_{\COMPcolor{1}}^{[#1,#2]}}
\newcommand{\COMPCtwo}[3]{\COMPcolor{C}_{\COMPcolor{2}}^{[#1,#2,#3]}}
\newcommand{\COMPCthree}[3]{\COMPcolor{C}_{\COMPcolor{3}}^{[#1,#2,#3]}}
\newcommand{\COMPCfour}[2]{\COMPcolor{C}_{\COMPcolor{4}}^{[#1,#2]}}
\newcommand{\COMPCfive}[1]{\COMPcolor{C}_{\COMPcolor{5}}^{[#1]}}
\newcommand{\COMPCsix}{\COMPcolor{C}_{\COMPcolor{6}}}
\newcommand{\COMPCseven}[1]{\COMPcolor{C}_{\COMPcolor{7}}^{[#1]}}
\newcommand{\COMPCeight}[1]{\COMPcolor{C}_{\COMPcolor{8}}^{[#1]}}
\newcommand{\COMPCnine}[1]{\COMPcolor{C}_{\COMPcolor{9}}^{[#1]}}
\newcommand{\COMPCten}[2]{\COMPcolor{C}_{\COMPcolor{10}}^{[#1,#2]}}
\newcommand{\COMPCeleven}{\COMPcolor{C}_{\COMPcolor{11}}}
\newcommand{\COMPCtwelve}[1]{\COMPcolor{C}_{\COMPcolor{12}}^{[#1]}}
\newcommand{\COMPCthirteen}{\COMPcolor{C}_{\COMPcolor{13}}}
\newcommand{\COMPCfourteen}[2]{\COMPcolor{C}_{\COMPcolor{14}}^{[#1,#2]}}
\newcommand{\COMPCfifteen}[1]{\COMPcolor{{C}}_{\COMPcolor{15}}^{[#1]}}
\newcommand{\COMPCsixteen}[3]{\COMPcolor{{C}}_{\COMPcolor{16}}^{[#1,#2,#3]}}
\newcommand{\COMPCseventeen}[1]{\COMPcolor{C}_{\COMPcolor{17}}^{[#1]}}

\def\SKIP{4pt}
\def\SKIPP{6pt}

\subsection{Abbreviations for expressions and functions}
\label{app:331-results-definitions}

We define the rescaled VEVs
\begin{align}
	\COMPs &:= \tfrac{\sqrt{6}}{6} \VEVV{s}{}, &
	\COMPxone &:= \tfrac{\VEVV{x}{1}}{3} ,&
	\COMPxtwo &:= \tfrac{\sqrt{3}}{3} \VEVV{x}{2}, 
\end{align}
the parameter combinations
{\small
\begin{align}
	\COMPlone &:= \lambda_{2} + \lambda_{3} - 32 \lambda_{4} - 2 \lambda_{5} , &
	\COMPltwo &:= 4 \lambda_{4} - \lambda_{5}, &
	\COMPlthree &:= 18 \lambda_{1} + \lambda_{2} + 7 \lambda_{3} + 34 \lambda_{4} + 4 \lambda_{5}, \\
	\COMProne &:= \rho_{3} - 2 \rho_{4}, &
	\COMPzone &:= \zeta_{1} - \zeta_{2},
\end{align}
}
and the normalizing factor
\begin{align}
\COMPN &:= \tfrac{1}{\sqrt{6} \VEVV{s}{} + 2 \VEVV{x}{1}} \left(18 \sqrt{2} m_{2} + \VEVV{x}{1} \left(16 \lambda_{4} - 4 \lambda_{5}\right)\right).
\end{align}

\noindent
For better visual clarity, we colored both the original and the rescaled VEV quantities \VEV{red}, while the parameters and their combinations are black.
We then proceed with two more layers of definitions. The first layer defines
{\small
\begingroup
\allowdisplaybreaks
\begin{align}
	\COMPaone &:=  
		- \tfrac{12}{\VEVV{v}{1}^{2}} \COMPN \COMPxtwo^{2} + \tfrac{6}{\VEVV{v}{1}^{2}} \COMPlone \left(4 \COMPs \COMPxone +
		\COMPxone^{2} - \COMPxtwo^{2}\right) + \tfrac{24}{\VEVV{v}{1}^{2}} \COMPltwo \left(- 3 \COMPs^{2} + 3 \COMPs \COMPxone +
		\COMPxtwo^{2}\right) \notag \\
		&\qquad + \tfrac{18 \sqrt{2}}{\VEVV{v}{1}^{2}} m_{1} \left(- \COMPs + 2 \COMPxone\right) 
		+ \tfrac{36 \sqrt{2}}{\VEVV{v}{1}^{2}} m_{2} \left(\COMPs + \COMPxone\right),\\[\SKIP]
	\COMPbone &:= 
		\tfrac{8 \sqrt{2}}{\VEVV{v}{1}^{2}} \COMPN \COMPxone \COMPxtwo^{2} - \tfrac{2 \sqrt{2}}{\VEVV{v}{1}^{2}} 
		\Bigl[4 \COMPs^{2} \COMPxone - 14 \COMPs \COMPxone^{2} + 2 \COMPs \COMPxtwo^{2} + 3 \COMPxone^{3} 
		- 3 \COMPxone \COMPxtwo^{2}\Bigr] \COMPlone \notag \\
		&\qquad - \tfrac{8 \sqrt{2}}{\VEVV{v}{1}^{2}} \COMPltwo \left(- 3 \COMPs^{3} - 6 \COMPs^{2} \COMPxone 
		+ 9 \COMPs \COMPxone^{2} + \COMPs \COMPxtwo^{2} + 2 \COMPxone \COMPxtwo^{2}\right) + \tfrac{3}{\VEVV{v}{1}^{2}} 
		m_{1} \left(4 \COMPs^{2} + 4 \COMPs \COMPxone + 3 \COMPxone^{2} - 3 \COMPxtwo^{2}\right) \notag \\
		&\qquad + \tfrac{12}{\VEVV{v}{1}^{2}} m_{2} \left(- 2 \COMPs^{2} - 8 \COMPs \COMPxone + 21 \COMPxone^{2} 
		- \COMPxtwo^{2}\right), \\[\SKIP]
	\COMPbtwo{\alpha}{\beta} &:= 
		\zeta_{2} \COMPxone + \tfrac{\COMPzone}{6} \left(\alpha \COMPs + \beta \COMPxone\right) + \tfrac{\sqrt{2}}{3} m'_{2},
		\\[\SKIP]
	\COMPbthree &:= 
		\zeta_{2} \COMPs - \tfrac{\COMPzone}{3} \COMPs + \tfrac{\COMPzone}{2} \COMPxone - \tfrac{\sqrt{2}}{3} m'_{2},
		\\[\SKIP]
	\COMPbfour &:= 
		16 \lambda_{4} \left(\COMPs + \COMPxone\right) + \COMPltwo \left(\COMPs - \COMPxone\right) - 3 \sqrt{2} m_{2},
		\\[\SKIP]
	\COMPcone &:= 
		\tfrac{\COMPN}{2} \COMPxtwo^{2} - \tfrac{\COMPlone}{6} \left(3 \COMPxone^{2} - \COMPxtwo^{2}\right) 
		- \tfrac{3}{2} \COMPltwo \left(2 \COMPs \COMPxone + \COMPxone^{2} + \COMPxtwo^{2}\right) 
		- \tfrac{\sqrt{2}}{4} m_{1} \left(- \COMPs + 3 \COMPxone\right) \notag \\
		&\qquad + \tfrac{\sqrt{2}}{2} m_{2} \left(5 \COMPs + 3 \COMPxone\right),
		\\[\SKIP]
	\COMPctwo &:= 
		\tfrac{\COMPN}{6 \VEVV{v}{1}^{2}} \COMPxtwo^{2} \left(65 \COMPxone^{2} + 9 \COMPxtwo^{2}\right) 
		- \tfrac{\COMPlone}{12 \VEVV{v}{1}^{2}} \Bigl[ - 16 \COMPs^{3} \COMPxone + 116 \COMPs^{2} \COMPxone^{2} 
		- 20 \COMPs^{2} \COMPxtwo^{2} - 168 \COMPs \COMPxone^{3} + 96 \COMPs \COMPxone \COMPxtwo^{2} \notag \\
		&\qquad + 45 \COMPxone^{4} - 36 \COMPxone^{2} \COMPxtwo^{2} - 9 \COMPxtwo^{4}\Bigr] - 
		\tfrac{\COMPltwo}{3 \VEVV{v}{1}^{2}} \Bigl[12 \COMPs^{4} + 60 \COMPs^{3} \COMPxone - 207 \COMPs^{2} \COMPxone^{2} 
		- 31 \COMPs^{2} \COMPxtwo^{2} + 135 \COMPs \COMPxone^{3} \notag \\
		&\qquad + 7 \COMPs \COMPxone \COMPxtwo^{2} + 65 \COMPxone^{2} \COMPxtwo^{2} + 9 \COMPxtwo^{4}\Bigr] 
		- \tfrac{\sqrt{2}}{4 \VEVV{v}{1}^{2}} \Bigl[4 \COMPs^{3} + 16 \COMPs^{2} \COMPxone - 39 \COMPs \COMPxone^{2} 
		- 15 \COMPs \COMPxtwo^{2} + 9 \COMPxone^{3} \notag \\
		&\qquad + 27 \COMPxone \COMPxtwo^{2}\Bigr] m_{1} + \tfrac{\sqrt{2}}{2 \VEVV{v}{1}^{2}} \Bigl[4 \COMPs^{3} 
		+ 28 \COMPs^{2} \COMPxone - 129 \COMPs \COMPxone^{2} - \COMPs \COMPxtwo^{2} + 117 \COMPxone^{3} 
		- 47 \COMPxone \COMPxtwo^{2}\Bigr] m_{2}.
\end{align}
\endgroup
}
These are then used in the second layer of definitions:
{\small
\begingroup
\allowdisplaybreaks
\begin{align}
	\COMPBone{\alpha} &:=  
		- \tfrac{\rho_{4}}{48} \left(- \alpha \COMPxtwo + \COMPs + \COMPxone\right) - \tfrac{\COMPaone}{288} 
		\left(3 \alpha \COMPxtwo + 2 \COMPs + 3 \COMPxone\right) + \tfrac{\sqrt{2}}{48} \COMPbone 
		+ \tfrac{\COMProne}{96} \left(\alpha \COMPxtwo - 2 \COMPs + \COMPxone\right), \\[\SKIP]
	\COMPBtwo{\alpha} &:= 
		\tfrac{\alpha}{16} \COMPaone \COMPxtwo + \tfrac{3}{4} \rho_{1} \left(\alpha \COMPxtwo + \COMPxone\right) 
		+ \tfrac{\COMPaone}{144} \left(- 2 \COMPs + 3 \COMPxone\right) - \tfrac{\sqrt{2}}{48} \COMPbone, \\[\SKIP]
	\COMPBthree{\alpha} &:= 
		\tfrac{\alpha}{16} \COMProne \COMPxtwo + \tfrac{\rho_{4}}{8} \left(\alpha \COMPxtwo + \COMPxone\right) 
		+ \tfrac{\COMPaone}{144} \left(- 2 \COMPs + 3 \COMPxone\right) - \tfrac{\sqrt{2}}{48} \COMPbone, \\[\SKIP]
	\COMPBfour{\alpha}{\beta} &:= 
		\tfrac{\beta}{12} \rho_{4} \left(\alpha \COMPxtwo + \COMPs + \COMPxone\right) + \tfrac{\COMPaone}{144} 
		\left(- 3 \alpha \COMPxtwo + 4 \COMPs + 3 \COMPxone\right) + \tfrac{\sqrt{2}}{24} \COMPbone + 
		\tfrac{\COMProne}{48} \left(\alpha \COMPxtwo + 3 \COMPxone\right), \\[\SKIP]
	\COMPBfive &:= 
		\tfrac{\COMPaone}{144} \left(- 2 \COMPs + 3 \COMPxone\right) - \tfrac{\sqrt{2}}{48} \COMPbone, \\[\SKIP]
	\COMPBsix{\alpha} &:=  - \tfrac{\zeta_{2}}{24} \left(\alpha \COMPxtwo - \COMPs + 2 \COMPxone\right) + 
	\tfrac{\COMPzone}{48} \left(- \alpha \COMPxtwo - 2 \COMPs + 3 \COMPxone\right) - \tfrac{\sqrt{2}}{24} m'_{2}, \\[\SKIP]
	\COMPBseven{\alpha} &:= \tfrac{\zeta_{2}}{48} \left(- \alpha \COMPxtwo - \COMPs + 2 \COMPxone\right) 
	+ \tfrac{\COMPzone}{48} \COMPs + \tfrac{\sqrt{2}}{48} m'_{2}.
\end{align}
\endgroup
}

{\small
\begingroup
\allowdisplaybreaks
\begin{align}
	\COMPCone{\alpha}{\beta} &:= 
		6 \beta \lambda_{4} \left(- 6 \alpha \COMPxone \COMPxtwo + 3 \COMPs \left(\alpha \COMPxtwo + 
		\COMPxone\right) + 3 \COMPxone^{2} - \COMPxtwo^{2}\right) - \tfrac{\beta}{24} \rho_{4} \VEVV{v}{1}^{2} 
		+ \tfrac{\COMPcone}{6} + \tfrac{\COMPlone}{36} \Bigl[ - 27 \alpha \COMPxone \COMPxtwo \notag \\
		&\qquad + 18 \beta \COMPs \left(\alpha \COMPxtwo + \COMPxone\right) - 6 \COMPs \COMPxone + 15 \COMPxone^{2} 
		- 4 \COMPxtwo^{2}\Bigr] - \tfrac{\COMProne}{72} \VEVV{v}{1}^{2} + \tfrac{\COMPltwo}{12} \Bigl[36 \alpha \beta 
		\COMPxone \COMPxtwo + 6 \COMPs^{2} \notag \\
		&\qquad + \COMPs \left(54 - 63 \beta\right) \left(\alpha \COMPxtwo + \COMPxone\right) + \COMPxone^{2} 
		\left(3 - 18 \beta\right) + \COMPxtwo^{2} \left(6 \beta + 1\right)\Bigr] \notag \\
		&\qquad + \tfrac{\sqrt{2}}{24} m_{1} \left(9 \alpha \COMPxtwo + 2 \COMPs + 6 \COMPxone\right) + 
		\tfrac{\sqrt{2}}{6} m_{2} \left(\alpha \COMPxtwo \left(27 \beta - 18\right) - 4 \COMPs 
		+ \COMPxone \left(27 \beta - 21\right)\right) \notag \\
		&\qquad + \tfrac{\COMPs}{2} \left(\alpha \COMPxtwo + \COMPxone\right) \left(- 3 \beta \lambda_{3} 
		+ \COMPlthree \left(1 - \beta\right)\right),\\[\SKIPP]
	\COMPCtwo{\alpha}{\beta}{\gamma} &:=  
		- \tfrac{3}{2} \gamma \lambda_{4} \Bigl[\COMPs^{2} \left(9 \alpha \beta + 3\right) 
		+ \COMPs \COMPxone \left(18 \alpha \beta - 6\right) + \COMPxone^{2} \left(9 \alpha \beta - 9\right) 
		+ \COMPxtwo^{2} \left(- 9 \alpha \beta + 1\right) \notag \\
		&\qquad + \COMPxtwo \left(6 \alpha + 6 \beta\right) \left(\COMPs - 2 \COMPxone\right)\Bigr] 
		+ \tfrac{\COMPcone}{6} + \tfrac{\COMPlone}{72} \Bigl[18 \gamma \left(\alpha \COMPxtwo + \COMPxone\right) 
		\left(\beta \COMPxtwo + \COMPxone\right) + 24 \COMPs \COMPxone + 12 \COMPxone^{2} \notag \\
		&\qquad + \COMPxtwo^{2} \left(9 \alpha \beta + 1\right) + \COMPxtwo \left(9 \alpha + 9 \beta\right) 
		\left(- 2 \COMPs + \COMPxone\right)\Bigr] \notag \\
		&\qquad + \tfrac{\COMPltwo}{24} \Bigl[\gamma \left(\COMPs^{2} \left(- 27 \alpha \beta - 9\right) 
		+ \COMPxone^{2} \left(27 \alpha \beta - 36\right) - \COMPxone \COMPxtwo \left(45 \alpha + 45 \beta\right) 
		+ \COMPxtwo^{2} \left(- 36 \alpha \beta + 3\right)\right) \notag \\
		&\qquad + 12 \COMPs^{2} + 24 \COMPxone^{2} + \COMPxone \COMPxtwo \left(18 \alpha + 18 \beta\right) 
		+ \COMPxtwo^{2} \left(18 \alpha \beta + 2\right)\Bigr] \notag \\
		&\qquad + \tfrac{\sqrt{2}}{48} m_{1} \left(4 \COMPs + 12 \COMPxone - \COMPxtwo \left(9 \alpha + 9 \beta\right)\right)
		 \notag \\
		&\qquad + \tfrac{\sqrt{2}}{24} \Bigl[27 \gamma \left(\COMPs \left(3 \alpha \beta + 1\right) + 
		\COMPxone \left(3 \alpha \beta - 1\right) + \COMPxtwo \left(\alpha + \beta\right)\right) - 16 \COMPs 
		+ 24 \COMPxone \notag \\
		&\qquad - \COMPxtwo \left(18 \alpha + 18 \beta\right)\Bigr] m_{2} + \tfrac{\VEVV{v}{1}^{2}}{144} 
		\left(3 \gamma \rho_{4} + \COMProne\right) + \tfrac{1}{4} \Bigl[ - 3 \gamma \lambda_{3} \notag \\
		&\qquad + \COMPlthree \left(1 - \gamma\right)\Bigr] \left(\alpha \COMPxtwo + \COMPxone\right) 
		\left(\beta \COMPxtwo + \COMPxone\right), \\[\SKIPP]
	\COMPCthree{\alpha}{\beta}{\gamma} &:= 
		\tfrac{\beta}{2} \COMPcone + \tfrac{\beta}{48} \COMProne \VEVV{v}{1}^{2} + \tfrac{\gamma}{6} \lambda_{3} 
		\left(\alpha \COMPxtwo + \COMPs + \COMPxone\right)^{2} + \lambda_{4} \Bigl[\alpha^{2} \gamma \COMPxtwo^{2} 
		+ 12 \alpha \beta \COMPxone \COMPxtwo - 4 \alpha \gamma \COMPs \COMPxtwo \notag \\
		&\qquad + 2 \alpha \gamma \COMPxone \COMPxtwo - 18 \beta \COMPxone^{2} - 2 \beta \COMPxtwo^{2} 
		+ 4 \gamma \COMPs^{2} - 4 \gamma \COMPs \COMPxone + \gamma \COMPxone^{2}\Bigr] + \tfrac{\rho_{4}}{96} 
		\VEVV{v}{1}^{2} \left(2 \beta - \gamma\right) \notag \\
		&\qquad - \tfrac{\COMPlone}{24} \Bigl[ - 12 \alpha \beta \COMPxone \COMPxtwo + 2 \alpha \gamma \COMPs \COMPxtwo 
		- 2 \alpha \gamma \COMPxone \COMPxtwo - 12 \beta \COMPs \COMPxone + 9 \beta \COMPxone^{2} - \beta \COMPxtwo^{2} 
		+ 2 \gamma \COMPs \COMPxone + 2 \gamma \COMPxone^{2}\Bigr] \notag \\
		&\qquad + \tfrac{\COMPltwo}{48} \Bigl[ - 72 \alpha \beta \COMPs \COMPxtwo - 36 \alpha \beta \COMPxone \COMPxtwo 
		- 8 \alpha \gamma \COMPs \COMPxtwo - 14 \alpha \gamma \COMPxone \COMPxtwo - 72 \beta \COMPs^{2} - 72 \beta 
		\COMPs \COMPxone + 90 \beta \COMPxone^{2} \notag \\
		&\qquad + 18 \beta \COMPxtwo^{2} - 16 \gamma \COMPs^{2} - 8 \gamma \COMPs \COMPxone + 17 \gamma \COMPxone^{2} 
		+ \gamma \COMPxtwo^{2}\Bigr] \notag \\
		&\qquad - \tfrac{\sqrt{2}}{8} m_{1} \left(3 \alpha \beta \COMPxtwo + \alpha \gamma \COMPxtwo + 4 \beta \COMPs 
		+ \gamma \COMPs + \gamma \COMPxone\right) + \tfrac{\sqrt{2}}{8} \Bigl[6 \alpha \beta \COMPxtwo 
		- \alpha \gamma \COMPxtwo - 4 \beta \COMPs + 18 \beta \COMPxone \notag \\
		&\qquad - 10 \gamma \COMPs - \gamma \COMPxone\Bigr] m_{2},\\[\SKIPP]
	\COMPCfour{\alpha}{\beta} &:= 
		\tfrac{\beta}{6} \lambda_{3} \left(- \COMPs + 2 \COMPxone\right)^{2} - \tfrac{\beta}{24} \rho_{4} \VEVV{v}{1}^{2} 
		- \tfrac{\beta}{72} \COMProne \VEVV{v}{1}^{2} + 4 \lambda_{4} \left(- 2 \alpha \COMPxtwo^{2} + \beta \COMPs^{2} 
		+ 2 \beta \COMPs \COMPxone + \beta \COMPxone^{2}\right) \notag \\
		&\qquad + \tfrac{\COMPcone}{6} \left(6 \alpha + \beta\right) + \tfrac{\COMPlone}{36} \left(6 \alpha 
		+ \beta\right) \left(3 \COMPxone^{2} - \COMPxtwo^{2}\right) + \tfrac{\COMPltwo}{12} \Bigl[36 \alpha \COMPs 
		\COMPxone + 18 \alpha \COMPxone^{2} + 12 \alpha \COMPxtwo^{2} + 2 \beta \COMPs^{2} \notag \\
		&\qquad + 4 \beta \COMPs \COMPxone + 2 \beta \COMPxone^{2} + 3 \beta \COMPxtwo^{2}\Bigr] 
		+ \tfrac{\sqrt{2}}{24} m_{1} \left(6 \alpha + \beta\right) \left(- \COMPs + 3 \COMPxone\right) \notag \\
		&\qquad - \tfrac{\sqrt{2}}{12} m_{2} \left(30 \alpha \COMPs + 18 \alpha \COMPxone + 23 \beta \COMPs 
		+ 3 \beta \COMPxone\right), \\[\SKIPP]
	\COMPCfive{\alpha} &:=  
		- 3 \alpha \lambda_{3} \COMPs^{2} + \tfrac{\alpha}{12} \rho_{4} \VEVV{v}{1}^{2} - \tfrac{\COMPcone}{9} 
		\left(\alpha - 7\right) - \tfrac{2}{3} \COMPlthree \COMPs^{2} \left(\alpha - 1\right) + \tfrac{\COMPlone}{54} 
		\Bigl[27 \alpha \COMPs^{2} + 6 \alpha \COMPs \COMPxone + 12 \alpha \COMPxone^{2} \notag \\
		&\qquad + 4 \alpha \COMPxtwo^{2} + 12 \COMPs \COMPxone - 3 \COMPxone^{2} - \COMPxtwo^{2}\Bigr] 
		+ \tfrac{\COMProne}{108} \VEVV{v}{1}^{2} \left(\alpha + 2\right) - \tfrac{\COMPltwo}{18} \Bigl[ - 21 \alpha 
		\COMPs^{2} + 111 \alpha \COMPxone^{2} + 37 \alpha \COMPxtwo^{2} \notag \\
		&\qquad + 12 \COMPs^{2} - 75 \COMPxone^{2} - 25 \COMPxtwo^{2}\Bigr] + \tfrac{\sqrt{2}}{36} m_{1} 
		\left(7 \alpha \COMPs + 3 \alpha \COMPxone - 22 \COMPs + 6 \COMPxone\right) \notag \\
		&\qquad + \tfrac{\sqrt{2}}{9} m_{2} \left(67 \alpha \COMPs + 3 \alpha \COMPxone - 37 \COMPs + 6 \COMPxone\right),
		\\[\SKIPP]
	\COMPCsix &:=  
		- 2 \lambda_{3} \left(3 \COMPxone^{2} + \COMPxtwo^{2}\right) + \tfrac{\rho_{4}}{6} \VEVV{v}{1}^{2} 
		+ \tfrac{\COMPcone}{3} + \tfrac{\COMPlone}{18} \left(12 \COMPs \COMPxone + 15 \COMPxone^{2} + 5 \COMPxtwo^{2}\right) 
		+ \tfrac{\COMProne}{18} \VEVV{v}{1}^{2} \notag \\
		&\qquad + \tfrac{\COMPltwo}{6} \left(- 12 \COMPs^{2} + 3 \COMPxone^{2} + \COMPxtwo^{2}\right) 
		+ \tfrac{\sqrt{2}}{6} m_{1} \left(\COMPs + 3 \COMPxone\right) + \tfrac{\sqrt{2}}{3} m_{2} \left(23 \COMPs 
		+ 6 \COMPxone\right), \\[\SKIPP]
	\COMPCseven{\alpha} &:= 
		\tfrac{3 \sqrt{2}}{4} \alpha m_{1} \COMPxtwo - 16 \lambda_{4} \Bigl[ - 2 \alpha \COMPs \COMPxtwo 
		+ 4 \alpha \COMPxone \COMPxtwo + \COMPs^{2} + 2 \COMPs \COMPxone + \COMPxone^{2} - \COMPxtwo^{2}\Bigr] 
		+ \tfrac{\rho_{4}}{12} \VEVV{v}{1}^{2} \notag \\
		&\qquad - \tfrac{\COMPlone}{2} \COMPxtwo \left(- 2 \alpha \COMPs + 3 \alpha \COMPxone - \COMPxtwo\right) 
		+ \tfrac{\COMProne}{24} \VEVV{v}{1}^{2} + \COMPltwo \left(4 \alpha \COMPxone \COMPxtwo - \COMPs^{2} 
		+ \COMPxone^{2} - \COMPxtwo^{2}\right) \notag \\
		&\qquad + 3 \sqrt{2} m_{2} \left(\COMPs + \COMPxone\right),\\[\SKIPP]
	\COMPCeight{\alpha} &:=  
		- 4 \lambda_{4} \Bigl[ - 4 \alpha \COMPs \COMPxtwo + 2 \alpha \COMPxone \COMPxtwo + 4 \COMPs^{2} 
		- 4 \COMPs \COMPxone + \COMPxone^{2} + \COMPxtwo^{2}\Bigr] + \tfrac{\rho_{4}}{24} \VEVV{v}{1}^{2} 
		+ \tfrac{\COMPcone}{2} \notag \\
		&\qquad + \tfrac{\COMPlone}{24} \left(12 \alpha \COMPs \COMPxtwo + 24 \COMPs \COMPxone + 3 \COMPxone^{2} 
		+ \COMPxtwo^{2}\right) + \tfrac{\COMProne}{48} \VEVV{v}{1}^{2} + \tfrac{\COMPltwo}{2} \left(\alpha \COMPxone 
		\COMPxtwo + \COMPs^{2} + 2 \COMPxone^{2} + \COMPxtwo^{2}\right) \notag \\
		&\qquad + \tfrac{\sqrt{2}}{8} m_{1} \left(3 \alpha \COMPxtwo + 2 \COMPs + 6 \COMPxone\right) + 
		\tfrac{\sqrt{2}}{2} m_{2} \left(2 \COMPs + 3 \COMPxone\right), \\[\SKIPP]
	\COMPCnine{\alpha} &:= 
		\tfrac{\rho_{4}}{6} \left(2 \alpha \COMPs \COMPxtwo + 2 \alpha \COMPxone \COMPxtwo + \COMPs^{2} 
		+ 2 \COMPs \COMPxone + \COMPxone^{2} + \COMPxtwo^{2}\right) + \tfrac{\COMPaone}{144} 
		\Bigl[ - 4 \alpha \COMPs \COMPxtwo + 6 \alpha \COMPxone \COMPxtwo + 8 \COMPs^{2} \notag \\
		&\qquad + 20 \COMPs \COMPxone + 3 \COMPxone^{2} - 9 \COMPxtwo^{2}\Bigr] + \tfrac{\sqrt{2}}{24} \COMPbone 
		\left(- \alpha \COMPxtwo - 4 \COMPs + 5 \COMPxone\right) + \tfrac{\COMProne}{48} \Bigl[8 \alpha 
		\COMPs \COMPxtwo + 2 \alpha \COMPxone \COMPxtwo + 8 \COMPs^{2} \notag \\
		&\qquad - 8 \COMPs \COMPxone + 11 \COMPxone^{2} + 3 \COMPxtwo^{2}\Bigr], \\[\SKIPP]
	\COMPCten{\alpha}{\beta} &:= 
		\tfrac{\kappa}{96} \VEVV{v}{1}^{2} - \tfrac{\zeta_{2}}{16} \Bigl[6 \alpha \beta \COMPs \COMPxtwo 
		- 12 \alpha \beta \COMPxone \COMPxtwo + 6 \alpha \COMPxone \COMPxtwo + 6 \beta \COMPs \COMPxone 
		+ 6 \beta \COMPxone^{2} - 2 \beta \COMPxtwo^{2} - 3 \COMPxone^{2} + \COMPxtwo^{2}\Bigr] \notag \\
		&\qquad - \tfrac{\COMPzone}{32} \left(4 \alpha \COMPs \COMPxtwo - 6 \alpha \COMPxone \COMPxtwo + 4 \COMPs \COMPxone 
		+ 3 \COMPxone^{2} - \COMPxtwo^{2}\right) - \tfrac{\sqrt{2}}{8} m'_{2} \left(\alpha \COMPxtwo + \COMPxone\right), 
		\\[\SKIPP]
	\COMPCeleven &:= 
		\tfrac{\kappa}{96} \VEVV{v}{1}^{2} + \tfrac{\zeta_{2}}{48} \left(- 6 \COMPs \COMPxone + 3 \COMPxone^{2} 
		+ \COMPxtwo^{2}\right) - \tfrac{\COMPzone}{96} \left(4 \COMPs \COMPxone + \COMPxone^{2} - \COMPxtwo^{2}\right) 
		- \tfrac{\sqrt{2}}{24} m'_{2} \left(- \COMPs + 2 \COMPxone\right),
		\\[\SKIPP]
	\COMPCtwelve{\alpha} &:= 
		\tfrac{\zeta_{2}}{48} \left(3 \alpha \COMPs \COMPxtwo + 3 \COMPs \COMPxone + 3 \COMPxone^{2} 
		+ \COMPxtwo^{2}\right) + \tfrac{\COMPzone}{48} \left(\alpha \COMPs \COMPxtwo - \alpha \COMPxone \COMPxtwo 
		+ \COMPs \COMPxone + \COMPxone^{2}\right) \notag \\
		&\qquad + \tfrac{\sqrt{2}}{24} m'_{2} \left(\alpha \COMPxtwo + \COMPs + \COMPxone\right),
		\\[\SKIPP]
	\COMPCthirteen &:=  
		- \tfrac{\kappa}{48} \VEVV{v}{1}^{2} - \tfrac{\zeta_{2}}{8} \left(3 \COMPxone^{2} 
		+ \COMPxtwo^{2}\right) - \tfrac{\COMPzone}{16} \left(- 2 \COMPs^{2} + 3 \COMPxone^{2} 
		+ \COMPxtwo^{2}\right) - \tfrac{\sqrt{2}}{4} m'_{2} \COMPs,
		\\[\SKIPP]
	\COMPCfourteen{\alpha}{\beta} &:= 
		\tfrac{3}{8} \rho_{4} \left(\alpha \COMPxtwo + \COMPxone\right) \left(\beta \COMPxtwo + \COMPxone\right) 
		+ \tfrac{\COMPaone}{48} \Bigl[ - 2 \alpha \COMPs \COMPxtwo + 3 \alpha \COMPxone \COMPxtwo 
		- 2 \beta \COMPs \COMPxtwo + 3 \beta \COMPxone \COMPxtwo + 4 \COMPs \COMPxone \notag \\
		&\qquad + 3 \COMPxone^{2} - \COMPxtwo^{2}\Bigr] + \tfrac{\sqrt{2}}{16} \COMPbone \left(- \alpha \COMPxtwo 
		- \beta \COMPxtwo + 2 \COMPxone\right) + \tfrac{\COMProne}{48} \left(9 \alpha \beta \COMPxtwo^{2} + 
		18 \COMPxone^{2} + \COMPxtwo^{2}\right), \\[\SKIPP]
	\COMPCfifteen{\alpha} &:=  
		- \tfrac{\rho_{4}}{12} \Bigl[7 \alpha \COMPs^{2} + 8 \alpha \COMPs \COMPxone + \alpha \COMPxone^{2} 
		+ 3 \alpha \COMPxtwo^{2} - 9 \COMPs^{2} - 9 \COMPxone^{2} - 3 \COMPxtwo^{2}\Bigr] + \tfrac{\COMPaone}{36} 
		\Bigl[ - \alpha \COMPs^{2} + 2 \alpha \COMPs \COMPxone + 3 \alpha \COMPxone^{2} \notag \\
		&\qquad + 3 \COMPs^{2} + 6 \COMPs \COMPxone - 3 \COMPxtwo^{2}\Bigr] + \tfrac{\sqrt{2}}{12} \COMPbone 
		\left(\alpha \COMPs + \alpha \COMPxone - 3 \COMPs + 3 \COMPxone\right) + \tfrac{\COMProne}{12} \Bigl[ 
		- 4 \alpha \COMPs^{2} - 2 \alpha \COMPs \COMPxone + 2 \alpha \COMPxone^{2} \notag \\
		&\qquad - \alpha \COMPxtwo^{2} + 6 \COMPs^{2} - 6 \COMPs \COMPxone + 6 \COMPxone^{2} + \COMPxtwo^{2}\Bigr],
		\\[\SKIPP]
	\COMPCsixteen{\alpha}{\beta}{\gamma} &:=  
		- 2 \lambda_{4} \Bigl[9 \alpha \beta \COMPs \COMPxtwo - 2 \alpha \gamma \COMPs \COMPxtwo 
		- 14 \alpha \gamma \COMPxone \COMPxtwo + 9 \beta \COMPs^{2} - 9 \beta \COMPs \COMPxone 
		+ 9 \beta \COMPxone^{2} + 3 \beta \COMPxtwo^{2} + 8 \gamma \COMPs^{2} \notag \\
		&\qquad - 2 \gamma \COMPs \COMPxone + 17 \gamma \COMPxone^{2} + \gamma \COMPxtwo^{2}\Bigr] 
		+ \tfrac{\rho_{4}}{16} \VEVV{v}{1}^{2} \left(\beta + \gamma\right) + \tfrac{\COMPcone}{2} 
		- \tfrac{\COMPlone}{24} \Bigl[ - 12 \alpha \gamma \COMPs \COMPxtwo - 12 \alpha \gamma \COMPxone \COMPxtwo \notag \\
		&\qquad + 12 \alpha \COMPs \COMPxtwo + 12 \gamma \COMPs \COMPxone + 12 \gamma \COMPxone^{2} - 24 \COMPs \COMPxone 
		- 3 \COMPxone^{2} - \COMPxtwo^{2}\Bigr] + \tfrac{\COMProne}{48} \VEVV{v}{1}^{2} + \tfrac{\COMPltwo}{8} 
		\Bigl[ - 6 \alpha \beta \COMPxone \COMPxtwo \notag \\
		&\qquad - 4 \alpha \gamma \COMPs \COMPxtwo - 18 \alpha \gamma \COMPxone \COMPxtwo - 12 \beta \COMPs^{2} 
		+ 3 \beta \COMPxone^{2} + 3 \beta \COMPxtwo^{2} - 16 \gamma \COMPs^{2} - 4 \gamma \COMPs \COMPxone 
		+ 3 \gamma \COMPxone^{2} - 5 \gamma \COMPxtwo^{2} \notag \\
		&\qquad + 12 \COMPs^{2} + 6 \COMPxone^{2} + 2 \COMPxtwo^{2}\Bigr] - \tfrac{\sqrt{2}}{8} m_{1} 
		\left(3 \alpha \COMPxtwo + 6 \gamma \COMPs + 6 \gamma \COMPxone - 2 \COMPs - 6 \COMPxone\right) 
		- \tfrac{\sqrt{2}}{4} \Bigl[ - 9 \alpha \beta \COMPxtwo \notag \\
		&\qquad - 3 \alpha \gamma \COMPxtwo + 6 \alpha \COMPxtwo - 18 \beta \COMPs + 9 \beta \COMPxone 
		- 18 \gamma \COMPs + 9 \gamma \COMPxone + 8 \COMPs - 12 \COMPxone\Bigr] m_{2}, 
		\\[\SKIPP]
	\COMPCseventeen{\alpha} &:= 
		\lambda_{4} \left(- 2 \alpha \COMPs \COMPxtwo - 2 \alpha \COMPxone \COMPxtwo + 6 \COMPs \COMPxone 
		- 3 \COMPxone^{2} + \COMPxtwo^{2}\right) + \tfrac{\rho_{4}}{96} \VEVV{v}{1}^{2} \notag \\
		&\qquad + \tfrac{\COMPltwo}{16} \left(- 2 \alpha \COMPs \COMPxtwo + 2 \alpha \COMPxone \COMPxtwo 
		+ 6 \COMPs \COMPxone + 3 \COMPxone^{2} - \COMPxtwo^{2}\right) - \tfrac{3 \sqrt{2}}{8} m_{2} 
		\left(- \alpha \COMPxtwo + 3 \COMPxone\right).
\end{align}
\endgroup
}

The first layer quantities are labeled by lowercase letters, while capital letters denote the definitions of the second layer. For improved visual clarity, we colored the quantities of both layers \COMPcolor{blue}.
The lowercase letters $a,b,c$ and uppercase letters $A,B,C$ denote quantities with mass dimensions $0$,$1$,$2$, respectively. Some of the defined quantities are functions of numeric parameters, denoted by $\alpha,\beta,\gamma$.

\subsection{The 331 vacuum and mass matrices}
\label{app:331-results-masses}

Given the definitions of Appendix~\ref{app:331-results-definitions}, the solution to the stationarity conditions can be expressed very simply as 
\begin{align}
	M_X^{2} &=  
		- \tfrac{\rho_{1}}{2} \VEVV{v}{1}^{2} + \COMPcone - \tfrac{\COMPlthree}{6} \left(2 \COMPs^{2} 
		+ 3 \COMPxone^{2} + \COMPxtwo^{2}\right),
        \label{eq:vacuum-331-begin}
		\\
	M_Y^{2} &=  
		- \lambda_{Y} \VEVV{v}{1}^{2} - \tfrac{3}{2} \rho_{1} \left(2 \COMPs^{2} + 3 \COMPxone^{2} 
		+ \COMPxtwo^{2}\right) + \COMPctwo + \tfrac{\COMProne}{36} \left(2 \COMPs - 3 \COMPxone\right)^{2},
		\\
	\rho_{2} &= 3 \rho_{4} + \COMPaone + \COMProne, 
	\\
	m'_{1} &= \COMPbone - \tfrac{\sqrt{2}}{3} \COMProne \left(2 \COMPs - 3 \COMPxone\right).
    \label{eq:vacuum-331-end}
\end{align}
Note that expanding the quantities $\COMPaone$, $\COMPbone$, $\COMPcone$ and $\COMPctwo$, as well as $\mathcal{N}$ therein, reveals several expressions appearing in denominators. Furthermore, \cref{tab:masses-gauge} requires a non-vanishing $\VEVV{x}{2}$ for breaking rank. The above considerations imply that the vacuum solution as stated in Eqs.~\eqref{eq:vacuum-331-begin}--\eqref{eq:vacuum-331-end} is valid only if 
\begin{align}
    \VEVV{v}{1}&\neq 0,&
    \sqrt{6}\,\VEVV{s}{} + 2\VEVV{x}{1}&\neq 0, &
    \VEVV{x}{2}&\neq 0.
\end{align}

The mass matrices for the irreps of Table~\ref{tab:331-irreps}, with the stationarity solution inserted, are then as follows. Those of larger size are presented in block form as
{\small
\begin{align}
	M^{2}_{(1,1,0)} &= \MATP{ \mathsf{A}_{1} &  0 \\[4pt]  0 &  \mathsf{D}_{1}
    }{\vphantom{\biggl|}}_{5+5}, &
	M^{2}_{(1,1,+1)} &= \MATP{ \mathsf{A}_{2} &  0 \\[4pt]  0 &  \mathsf{D}_{2}
    }{\vphantom{\biggl|}}_{2+2}, &
	M^{2}_{(1,8,0)} &= 
		\MATP{ \mathsf{A}_{3} &  \mathsf{B}_{3} \\[4pt]  \mathsf{B}_{3}^{\dagger} & 
		 \mathsf{D}_{3}
		}{\vphantom{\biggl|}}_{3+3}, 
    \label{eq:masses-331-begin}
    \\[\SKIP]
	M^{2}_{(3,\bar{3},- \frac{2}{3})} &= 
		\MATP{ \mathsf{A}_{4} &  \mathsf{B}_{4} \\[4pt]  \mathsf{B}_{4}^{\dagger} &  \mathsf{D}_{4}
		}{\vphantom{\biggl|}}_{3+3}, &
	M^{2}_{(3,\bar{3},+\frac{1}{3})} &= 
		\MATP{ \mathsf{A}_{5} &  \mathsf{B}_{5} \\[4pt]  \mathsf{B}_{5}^{\dagger} &  \mathsf{D}_{5}
		}{\vphantom{\biggl|}}_{4+4},
\end{align}
}
where subscripts specify the dimensions of the split. The blocks have the explicit form
\begingroup
\allowdisplaybreaks
\begin{align}
	\mathsf{A}_{1} &= \scalebox{0.75}{$ 
		\MATP{ \COMPCfive{0} &  \frac{\sqrt{6}}{3} \COMPCone{1}{0} &  \sqrt{2} \COMPCone{- \frac{1}{3}}{0} &  \frac{\sqrt{3}}{3} i \VEVV{v}{1} \left(3 \rho_{1} \COMPs - 4 \COMPBfive\right) &  \frac{- \sqrt{3}}{3} i \VEVV{v}{1} \left(3 \rho_{1} \COMPs - 4 \COMPBfive\right) \\[4pt]  \frac{\sqrt{6}}{3} \COMPCone{1}{0} &  \COMPCtwo{1}{1}{0} &  \sqrt{3} \COMPCtwo{1}{- \frac{1}{3}}{0} &  \sqrt{2} i \VEVV{v}{1} \COMPBtwo{1} &  - \sqrt{2} i \VEVV{v}{1} \COMPBtwo{1} \\[4pt]  \sqrt{2} \COMPCone{- \frac{1}{3}}{0} &  \sqrt{3} \COMPCtwo{1}{- \frac{1}{3}}{0} &  3 \COMPCtwo{- \frac{1}{3}}{- \frac{1}{3}}{0} &  \sqrt{6} i \VEVV{v}{1} \COMPBtwo{- \frac{1}{3}} &  - \sqrt{6} i \VEVV{v}{1} \COMPBtwo{- \frac{1}{3}} \\[4pt]  \frac{- \sqrt{3}}{3} i \VEVV{v}{1} \left(3 \rho_{1} \COMPs - 4 \COMPBfive\right) &  - \sqrt{2} i \VEVV{v}{1} \COMPBtwo{1} &  - \sqrt{6} i \VEVV{v}{1} \COMPBtwo{- \frac{1}{3}} &  \lambda_{Y} \VEVV{v}{1}^{2} &  - \lambda_{Y} \VEVV{v}{1}^{2} \\[4pt]  \frac{\sqrt{3}}{3} i \VEVV{v}{1} \left(3 \rho_{1} \COMPs - 4 \COMPBfive\right) &  \sqrt{2} i \VEVV{v}{1} \COMPBtwo{1} &  \sqrt{6} i \VEVV{v}{1} \COMPBtwo{- \frac{1}{3}} &  - \lambda_{Y} \VEVV{v}{1}^{2} &  \lambda_{Y} \VEVV{v}{1}^{2}
		}
		$}, \\[\SKIPP]
	\mathsf{D}_{1} &= \scalebox{0.8}{$ 
		\MATP{ \COMPCsix &  - \sqrt{2} \COMPCten{1}{0} &  - \sqrt{6} \COMPCten{- \frac{1}{3}}{0} &  \frac{i}{4} \VEVV{v}{1} \COMPbtwo{2}{-3} &  \frac{-1}{4} i \VEVV{v}{1} \COMPbtwo{2}{-3} \\[4pt]  - \sqrt{2} \COMPCten{1}{0} &  \COMPCfourteen{1}{1} &  \sqrt{3} \COMPCfourteen{1}{- \frac{1}{3}} &  \sqrt{2} i \VEVV{v}{1} \COMPBthree{1} &  - \sqrt{2} i \VEVV{v}{1} \COMPBthree{1} \\[4pt]  - \sqrt{6} \COMPCten{- \frac{1}{3}}{0} &  \sqrt{3} \COMPCfourteen{1}{- \frac{1}{3}} &  3 \COMPCfourteen{- \frac{1}{3}}{- \frac{1}{3}} &  \sqrt{6} i \VEVV{v}{1} \COMPBthree{- \frac{1}{3}} &  - \sqrt{6} i \VEVV{v}{1} \COMPBthree{- \frac{1}{3}} \\[4pt]  \frac{-1}{4} i \VEVV{v}{1} \COMPbtwo{2}{-3} &  - \sqrt{2} i \VEVV{v}{1} \COMPBthree{1} &  - \sqrt{6} i \VEVV{v}{1} \COMPBthree{- \frac{1}{3}} &  \frac{\VEVV{v}{1}^{2}}{24} \left(2 \rho_{4} + \COMProne\right) &  \frac{-1}{24} \VEVV{v}{1}^{2} \left(2 \rho_{4} + \COMProne\right) \\[4pt]  \frac{i}{4} \VEVV{v}{1} \COMPbtwo{2}{-3} &  \sqrt{2} i \VEVV{v}{1} \COMPBthree{1} &  \sqrt{6} i \VEVV{v}{1} \COMPBthree{- \frac{1}{3}} &  \frac{-1}{24} \VEVV{v}{1}^{2} \left(2 \rho_{4} + \COMProne\right) &  \frac{\VEVV{v}{1}^{2}}{24} \left(2 \rho_{4} + \COMProne\right)
		}
		$}, \\[\SKIPP]
	\mathsf{A}_{2} &= \scalebox{1.00}{$ 
		\MATP{ \COMPCsixteen{1}{0}{0} &  \sqrt{3} i \VEVV{v}{1} \COMPBfour{1}{0} \\[4pt]  - \sqrt{3} i \VEVV{v}{1} \COMPBfour{1}{0} &  3 \left(3 \COMPxone + \COMPxtwo\right) \COMPBfour{1}{0}
		}
		$}, \\[\SKIPP]
	\mathsf{D}_{2} &= \scalebox{1.00}{$ 
		\MATP{ 3 \left(3 \COMPxone - \COMPxtwo\right) \COMPBfour{-1}{0} &  \sqrt{3} i \VEVV{v}{1} \COMPBfour{-1}{0} \\[4pt]  - \sqrt{3} i \VEVV{v}{1} \COMPBfour{-1}{0} &  \COMPCsixteen{-1}{0}{0}
		}
		$}, \\[\SKIPP]
	\mathsf{A}_{3} &= \scalebox{0.75}{$ 
		\MATP{ 6 \lambda_{4} \left(- \COMPxtwo^{2} + \left(\COMPs + \COMPxone\right)^{2}\right) - \frac{3}{2} \COMPbfour \left(\COMPs + \COMPxone\right) + \frac{\VEVV{v}{1}^{2}}{24} \left(2 \rho_{4} + \COMProne\right) &  \frac{- \sqrt{2}}{8} i \COMPbthree \VEVV{v}{1} &  \frac{- \sqrt{2}}{32} i \VEVV{v}{1} \left(- \COMPzone \COMPxtwo + 2 \COMPbtwo{2}{-3}\right) \\[4pt]  \frac{\sqrt{2}}{8} i \COMPbthree \VEVV{v}{1} &  \COMPCfive{1} &  \COMPCone{1}{1} \\[4pt]  \frac{\sqrt{2}}{32} i \VEVV{v}{1} \left(- \COMPzone \COMPxtwo + 2 \COMPbtwo{2}{-3}\right) &  \COMPCone{1}{1} &  \COMPCtwo{1}{1}{1}
		}
		$}, \\[\SKIPP]
	\mathsf{B}_{3} &= \scalebox{0.8}{$ 
		\MATP{ \frac{- \sqrt{6}}{96} i \VEVV{v}{1} \left(\COMPzone \COMPxtwo + 6 \COMPbtwo{2}{-3}\right) &  \frac{\sqrt{2}}{8} i \VEVV{v}{1} \left(\rho_{4} \left(- \COMPs + \COMPxone\right) + 16 \COMPBfive\right) &  \frac{-1}{24} \VEVV{v}{1}^{2} \left(2 \rho_{4} + \COMProne\right) \\[4pt]  \sqrt{3} \COMPCone{- \frac{1}{3}}{1} &  \COMPCthirteen &  \frac{- \sqrt{2}}{8} i \COMPbthree \VEVV{v}{1} \\[4pt]  \sqrt{3} \COMPCtwo{1}{- \frac{1}{3}}{1} &  \COMPCten{1}{1} &  \frac{- \sqrt{2}}{32} i \VEVV{v}{1} \left(- \COMPzone \COMPxtwo + 2 \COMPbtwo{2}{-3}\right)
		}
		$}, \\[\SKIPP]
	\mathsf{D}_{3} &= \scalebox{0.83}{$ 
		\MATS{ 3 \COMPCtwo{- \frac{1}{3}}{- \frac{1}{3}}{1} &  \sqrt{3} \COMPCten{- \frac{1}{3}}{1} &  \frac{- \sqrt{6}}{96} i \VEVV{v}{1} \left(\COMPzone \COMPxtwo + 6 \COMPbtwo{2}{-3}\right) \\[4pt]  \sqrt{3} \COMPCten{- \frac{1}{3}}{1} &  \COMPCfifteen{0} &  \frac{\sqrt{2}}{8} i \VEVV{v}{1} \left(\rho_{4} \left(- \COMPs + \COMPxone\right) + 16 \COMPBfive\right) \\[4pt]  \frac{\sqrt{6}}{96} i \VEVV{v}{1} \left(\COMPzone \COMPxtwo + 6 \COMPbtwo{2}{-3}\right) &  \frac{- \sqrt{2}}{8} i \VEVV{v}{1} \left(\rho_{4} \left(- \COMPs + \COMPxone\right) + 16 \COMPBfive\right) &  6 \lambda_{4} \left(- \COMPxtwo^{2} + \left(\COMPs + \COMPxone\right)^{2}\right) - \frac{3}{2} \COMPbfour \left(\COMPs + \COMPxone\right) + \frac{\VEVV{v}{1}^{2}}{24} \left(2 \rho_{4} + \COMProne\right)
		}
		$}, \\[\SKIPP]
	\mathsf{A}_{4} &= \scalebox{0.9}{$ 
		\MATP{ \COMPCseven{1} &  i \VEVV{v}{1} \COMPBsix{1} &  - \sqrt{3} i \VEVV{v}{1} \COMPBsix{1} \\[4pt]  - i \VEVV{v}{1} \COMPBsix{1} &  \COMPCfour{1}{-1} &  \sqrt{3} \COMPCfour{0}{1} \\[4pt]  \sqrt{3} i \VEVV{v}{1} \COMPBsix{1} &  \sqrt{3} \COMPCfour{0}{1} &  \COMPCfour{1}{-3}
		}
		$}, \\[\SKIPP]
	\mathsf{B}_{4} &= \scalebox{0.9}{$ 
		\MATP{ 0 &  \frac{\sqrt{2}}{24} i \VEVV{v}{1} \left(2 \rho_{4} \left(- \COMPs + 2 \COMPxone\right) + 48 \COMPBfive - \COMPaone \COMPxtwo\right) &  \frac{\VEVV{v}{1}^{2}}{24} \left(2 \rho_{4} + \COMProne\right) \\[4pt]  \frac{\sqrt{6}}{4} \COMPbfour \COMPxtwo &  \sqrt{2} \COMPCeleven &  - i \VEVV{v}{1} \COMPBsix{-1} \\[4pt]  \frac{\sqrt{2}}{4} \COMPbfour \COMPxtwo &  - \sqrt{6} \COMPCeleven &  \sqrt{3} i \VEVV{v}{1} \COMPBsix{-1}
		}
		$}, \\[\SKIPP]
	\mathsf{D}_{4} &= \scalebox{0.75}{$ 
		\MATP{ - \COMPbfour \left(\COMPs + \COMPxone\right) &  0 &  0 \\[4pt]  0 &  \COMPCfifteen{1} &  \frac{- \sqrt{2}}{24} i \VEVV{v}{1} \left(2 \rho_{4} \left(- \COMPs + 2 \COMPxone\right) + 48 \COMPBfive + \COMPaone \COMPxtwo\right) \\[4pt]  0 &  \frac{\sqrt{2}}{24} i \VEVV{v}{1} \left(2 \rho_{4} \left(- \COMPs + 2 \COMPxone\right) + 48 \COMPBfive + \COMPaone \COMPxtwo\right) &  \COMPCseven{-1}
		}
		$}, \\[\SKIPP]
	\mathsf{A}_{5} &= \scalebox{0.9}{$ 
		\MATP{ \COMPCthree{1}{1}{-1} &  \sqrt{3} \COMPCthree{1}{0}{1} &  \sqrt{6} \COMPCseventeen{1} &  \sqrt{2} \COMPCtwelve{1} \\[4pt]  \sqrt{3} \COMPCthree{1}{0}{1} &  \COMPCthree{1}{1}{-3} &  \sqrt{2} \COMPCseventeen{1} &  - \sqrt{6} \COMPCtwelve{1} \\[4pt]  \sqrt{6} \COMPCseventeen{1} &  \sqrt{2} \COMPCseventeen{1} &  \COMPCeight{1} &  0 \\[4pt]  \sqrt{2} \COMPCtwelve{1} &  - \sqrt{6} \COMPCtwelve{1} &  0 &  \COMPCnine{1}
		}
		$}, \\[\SKIPP]
	\mathsf{B}_{5} &= \scalebox{0.9}{$ 
		\MATP{ \frac{- \sqrt{3}}{16} i \VEVV{v}{1} \COMPbtwo{0}{-2} &  \frac{-i}{48} \VEVV{v}{1} \left(4 \zeta_{2} \COMPxtwo - 3 \COMPbtwo{0}{-2}\right) &  \sqrt{2} i \VEVV{v}{1} \COMPBseven{1} &  \sqrt{6} i \VEVV{v}{1} \COMPBone{1} \\[4pt]  \frac{i}{48} \VEVV{v}{1} \left(4 \zeta_{2} \COMPxtwo + 3 \COMPbtwo{0}{-2}\right) &  \frac{\sqrt{3}}{16} i \VEVV{v}{1} \COMPbtwo{0}{-2} &  - \sqrt{6} i \VEVV{v}{1} \COMPBseven{1} &  \sqrt{2} i \VEVV{v}{1} \COMPBone{1} \\[4pt]  - \sqrt{2} i \VEVV{v}{1} \COMPBseven{-1} &  \sqrt{6} i \VEVV{v}{1} \COMPBseven{-1} &  0 &  - i \VEVV{v}{1} \COMPBfour{-1}{1} \\[4pt]  \sqrt{6} i \VEVV{v}{1} \COMPBone{-1} &  \sqrt{2} i \VEVV{v}{1} \COMPBone{-1} &  i \VEVV{v}{1} \COMPBfour{1}{1} &  0
		}
		$}, \\[\SKIPP]
	\mathsf{D}_{5} &= \scalebox{0.9}{$ 
		\MATP{ \COMPCthree{-1}{1}{-1} &  \sqrt{3} \COMPCthree{-1}{0}{1} &  - \sqrt{6} \COMPCseventeen{-1} &  \sqrt{2} \COMPCtwelve{-1} \\[4pt]  \sqrt{3} \COMPCthree{-1}{0}{1} &  \COMPCthree{-1}{1}{-3} &  - \sqrt{2} \COMPCseventeen{-1} &  - \sqrt{6} \COMPCtwelve{-1} \\[4pt]  - \sqrt{6} \COMPCseventeen{-1} &  - \sqrt{2} \COMPCseventeen{-1} &  \COMPCeight{-1} &  0 \\[4pt]  \sqrt{2} \COMPCtwelve{-1} &  - \sqrt{6} \COMPCtwelve{-1} &  0 &  \COMPCnine{-1}
		}
		$}.
\end{align}
\endgroup

\noindent
The smaller mass matrices are 
\begin{align}
	M^{2}_{(1,8,+1)} &= \scalebox{0.95}{$ 
		\MATS{ \COMPCsixteen{1}{1}{0} &  \frac{\sqrt{3}}{8} i \VEVV{v}{1} \COMPbtwo{2}{0} \\[4pt]  \frac{- \sqrt{3}}{8} i \VEVV{v}{1} \COMPbtwo{2}{0} &  \COMPCsixteen{-1}{1}{0}
		}
		$}, \\[\SKIPP]
	M^{2}_{(3,\bar{3},+\frac{4}{3})} &= 
		16 \lambda_{4} \left(- \COMPs^{2} + 4 \COMPs \COMPxone + 5 \COMPxone^{2} - \COMPxtwo^{2}\right) + \COMPcone 
		+ \tfrac{\COMPlone}{6} \left(12 \COMPs \COMPxone + 15 \COMPxone^{2} - \COMPxtwo^{2}\right) \notag \\
		&\qquad - \tfrac{\COMPltwo}{2} \left(- 4 \COMPs^{2} + 7 \COMPxone^{2} - 3 \COMPxtwo^{2}\right) 
		+ \tfrac{\sqrt{2}}{2} m_{1} \left(\COMPs + 3 \COMPxone\right) - \sqrt{2} m_{2} \COMPs, \\[\SKIPP]
	M^{2}_{(3,6,- \frac{2}{3})} &= 
		8 \lambda_{4} \left(- 2 \COMPs^{2} - \COMPs \COMPxone + \COMPxone^{2} - 2 \COMPxtwo^{2}\right) + \COMPcone 
		+ \tfrac{\COMPlone}{6} \left(3 \COMPxone^{2} - \COMPxtwo^{2}\right) + \tfrac{\sqrt{2}}{4} m_{1} \left(3 \COMPxone - \COMPs\right) \notag \\
		&\qquad - \tfrac{\COMPltwo}{2} \left(- 2 \COMPs^{2} - 2 \COMPs \COMPxone + 3 \COMPxone^{2} - 2 \COMPxtwo^{2}\right) 
		   + \tfrac{\sqrt{2}}{2} m_{2} \left(\COMPs + 3 \COMPxone\right), \\[\SKIPP]
	M^{2}_{(3,6,+\frac{1}{3})} &= \scalebox{0.9}{$ 
		\MATS{ \COMPCsixteen{1}{0}{1} &  \frac{- \sqrt{3}}{24} i \VEVV{v}{1} \left(2 \COMPbthree - 3 \COMPbtwo{0}{-2} + 2 \COMPbtwo{2}{-3}\right) \\[4pt]  \frac{\sqrt{3}}{24} i \VEVV{v}{1} \left(2 \COMPbthree - 3 \COMPbtwo{0}{-2} + 2 \COMPbtwo{2}{-3}\right) &  \COMPCsixteen{-1}{0}{1}
		}
		$}, \\[\SKIPP]
	M^{2}_{(8,8,0)} &=  
		- 12 \lambda_{4} \left(- 3 \COMPs^{2} + 3 \COMPxone^{2} + \COMPxtwo^{2}\right) + \COMPcone + \tfrac{3\COMPltwo - \COMPlone}{6}  
		\left(- 6 \COMPs^{2} + 3 \COMPxone^{2} + \COMPxtwo^{2}\right)  - \sqrt{2} (m_{1}+m_{2}) \COMPs.
\end{align}

\noindent
Finally, the remaining mass matrices are related by $CL$ parity to the previous ones, which we confirmed by explicit computation as a cross-check; they are 
\begin{align}
    M^{2}_{(8,1,0)} &= M^{2}_{(1,8,0)}, \\[\SKIP]
    M^{2}_{(8,1,+1)} &= M^{2}_{(1,8,+1)}, \\[\SKIP]
    M^{2}_{(6,3,-\frac{1}{3})} &= M^{2}_{(3,6,+\frac{1}{3})}, \\[\SKIP]
    M^{2}_{(6,3,+\frac{2}{3})} &= M^{2}_{(3,6,-\frac{2}{3})}.
    \label{eq:masses-331-end}
\end{align}


\footnotesize
\bibliographystyle{JHEPwithnote}
\providecommand{\noopsort}[1]{}\providecommand{\singleletter}[1]{#1}%

\providecommand{\href}[2]{#2}\begingroup\raggedright\endgroup


\end{document}